\documentclass[11pt]{article}

\usepackage[T1]{fontenc}
\usepackage[utf8]{inputenc}
\usepackage[margin=1in]{geometry}
\usepackage{amsmath,amssymb,amsthm,mathtools,mathrsfs}
\usepackage{microtype}
\usepackage[
  colorlinks=true,
  linkcolor=blue,
  citecolor=blue,
  urlcolor=blue
]{hyperref}

\newcommand{\matchcover}{\mathfrak H}

\numberwithin{equation}{section}

\newtheorem{theorem}{Theorem}[section]
\newtheorem{proposition}[theorem]{Proposition}
\newtheorem{lemma}[theorem]{Lemma}
\newtheorem{corollary}[theorem]{Corollary}

\theoremstyle{definition}
\newtheorem{definition}[theorem]{Definition}

\theoremstyle{remark}
\newtheorem{remark}[theorem]{Remark}

\newcommand{\C}{\mathbb C}

\newcommand{\Z}{\mathbb Z}
\newcommand{\OO}{\mathcal O}
\newcommand{\M}{\mathfrak M}
\newcommand{\X}{\mathcal X}
\newcommand{\D}{\mathcal D}
\newcommand{\W}{\mathcal W}
\newcommand{\Q}{\mathcal Q}
\newcommand{\HH}{\mathbb H}
\newcommand{\PP}{\mathcal P}
\newcommand{\LL}{\mathcal L}

\newcommand{\good}{\mathrm{good}}

\newcommand{\ext}{\mathrm{ext}}
\newcommand{\jv}{\mathbf j}
\newcommand{\kv}{\mathbf k}
\newcommand{\scrR}{\mathscr R}
\newcommand{\scrS}{\mathscr S}
\newcommand{\scrT}{\mathscr T}
\newcommand{\scrZ}{\mathscr Z}
\newcommand{\EE}{\mathcal E}
\newcommand{\Qhat}{\widehat Q}
\newcommand{\Beta}{\mathrm B}
\newcommand{\bmu}{\boldsymbol\mu}
\newcommand{\muhat}{\widehat{\boldsymbol\mu}}
\newcommand{\boxt}{\boxtimes}

\DeclareMathOperator{\Ber}{Ber}
\DeclareMathOperator{\Cone}{Cone}
\DeclareMathOperator{\Fib}{Fib}

\DeclareMathOperator{\Gr}{Gr}
\DeclareMathOperator{\Isom}{Isom}
\DeclareMathOperator{\Spin}{Spin}

\DeclareMathOperator{\GL}{GL}
\DeclareMathOperator{\rk}{rk}
\DeclareMathOperator{\ev}{ev}

\DeclareMathOperator{\id}{id}

\title{Spinor-Valued Measure on Punctured Supermoduli}

\author{Ron Donagi\\
Departments of Mathematics and Physics,\\
University of Pennsylvania,\\
Philadelphia, PA 19104, USA\\
\texttt{donagi@upenn.edu}}

\date{October 11, 2026}

\hypersetup{
  pdftitle={Spinor-Valued Measure on Punctured Supermoduli},
  pdfsubject={
    Derived determinants, equal-charge completion,
    and spacetime spin covariance
  }
}

\begin{document}

\maketitle

\begin{abstract}
We construct a geometric measure for smooth super Riemann surfaces
with $2r \geq 0$ Ramond punctures and $n \geq 0$ Neveu--Schwarz punctures,
whenever the underlying bosonic marked curve is stable.
It is holomorphic on the full cover of $\M\times\M^c$ parametrizing
integral homology matchings compatible with the transported intersection form.
The spin structures and the assignment of NS or Ramond type to each
label are independent on the two sides.
Ramond punctures carry spacetime spinor coefficients. Undecorated NS markings
contribute inverse insertion lines, to be paired with external data.

Ramond derivative constraints define perfect matter complexes.
Pairing their reduced-constant parts through ordinary topological
cohomology produces a shifted cone. For equal total quotient charges,
this cone has a local presentation by purely odd bundles of equal rank;
its determinant defines a section that is holomorphic everywhere, 
including at fermion-cohomology jump loci.

Matching ordinary periods on the good locus produces a
maximal isotropic subbundle of the combined Ramond residue space.
A comparison of complexes identifies quotient determinants with the
complementary minors of the top exterior tensor. 
The equal-charge completion is $Spin(10)$-invariant: it satisfies the
full spacetime spin Ward identities, including odd moduli directions.
The Ward identities preserve each choice of puncture chiralities.
Restricting the construction to the separately balanced sector is insufficient:
in a genus-two counterexample we find a nonzero quartic Ward obstruction.

For $r=0$ the Ward identities are automatic, and regularity holds also
on odd-spin components, where the good locus is empty and the measure vanishes
on the bosonic reduction. On even-spin
components the construction recovers the familiar scalar measure.
We also treat unequal Ramond counts by matching charges relative to their
chiral zero-mode values. The coefficients remain regular on the full
cover, and the Ward identities hold on components with dense joint good locus.

\end{abstract}

\newpage

\tableofcontents

\newpage

\section{Introduction and main results}
\label{sec:intro}

The goal of this work is to construct a geometric measure $\muhat$ for smooth super Riemann surfaces
with $2r$ Ramond punctures and $n$ Neveu--Schwarz punctures, where $r,n\geq 0$
and the underlying bosonic marked curve is stable.
The measure is holomorphic on the full homology-matching cover
$\matchcover\to\M\times\M^c$ of Section~\ref{sec:neighborhood}.
On the lifted quasi-diagonal the underlying pointed curves are conjugate
and the two spin structures are independent. A label can have either
type on either side, so all four combinations NS--NS, NS--R, R--NS
and R--R occur. Through Section~\ref{sec:physical} we take the number
$2r$ of Ramond labels to be equal on the two sides. Section~\ref{sec:unequal}
treats unequal counts.
The measure has spacetime spinor coefficients for $r>0$. For all $r$,
undecorated NS markings contribute inverse insertion lines.

For equal counts the measure is spacetime-covariant, i.e. 
invariant under the natural action of $\Spin(10)$.
It decomposes as the sum of its even and odd parts, 
$\widehat\mu=\widehat\mu^{[0]}+\widehat\mu^{[1]}$, 
and each summand has these same properties.
A sequel to this work will compare our geometric measure with physical vertex-operator correlators.

 Earlier joint work of the author and Nadia Ott used the even and odd
periods of a Ramond-punctured super Riemann surface, together with the
super Mumford isomorphism, to construct a scalar measure. For $g\geq2$
and $r\geq2$, that measure extends to a neighborhood of the diagonal
by a Hartogs argument \cite[Theorems~4.1 and~7.2]{DO24}. The present
construction uses the same period data and incorporates spacetime
spinor coefficients at the Ramond punctures. It gives a measure on the entire homology-matching cover and applies also to $r=1$.

The construction starts from Witten's Ramond constraints
\cite[Appendix~C]{Witten13} and Deligne's determinant regularity
argument, as presented in \cite[Section~2.2]{FKP24}.
It also uses the punctured super Mumford isomorphism
\cite[Theorem~B]{FKP20} and the family super Riemann bilinear
relations \cite[Sections~4--5]{Witten15}. 

Fix a five-dimensional polarization $V$ of the ten-dimensional quadratic target $V\oplus V^\vee$, a positive Hermitian
form $h_V$, and a pair of $2r$-tuples 
\[
\jv=(j_1,\ldots,j_{2r}),\qquad
\kv=(k_1,\ldots,k_{2r}),\qquad
0\leq j_i,k_i\leq5.
\]
We refer to these tuples as quotient profiles. We define their charges to be
\begin{equation}\label{eq:charge}
J(\jv)=\sum_i j_i,\qquad
J(\kv)=\sum_i k_i,\qquad
s=5r.
\end{equation}
A profile $\jv$ is \emph{balanced} if its charge 
$J(\jv)$ equals $s$.
This is Witten's chiral zero-mode condition
\cite[Appendix~C, equation~(C.3)]{Witten13}. 
A pair of (not necessarily balanced) profiles
has \emph{equal charge} if $J(\jv)=J(\kv)$. 
(We have not yet used the Hermitian form $h_V$.
It will be used later, to pair the left and right target-space factors 
in \eqref{eq:H} and to normalize their determinant lines.)

At each Ramond puncture we choose a quotient $V\twoheadrightarrow Q_i$
of rank $j_i$. Eventually, these quotients will vary over a Grassmannian.
Following Witten's Ramond derivative constraint \cite[Appendix~C]{Witten13}, our \emph{constrained matter sheaf} $\W_{\jv}$ is the sheaf of $\pi^{-1}\OO_T$-modules defined by:
\begin{equation}\label{eq:W-intro}
0\longrightarrow\W_{\jv}\longrightarrow\OO_{\X}\otimes V
\xrightarrow{\rho_{\jv}}
\bigoplus_i i_{i*}Z^1_{R_i/\M}\otimes Q_i
\longrightarrow0,
\end{equation}
where $\rho_{\jv}$ is the composition of restriction to a Ramond component, 
relative differentiation, and projection onto $Q_i$, cf. \eqref{eq:W-sequence}.

We introduce the \emph{constrained matter complex} $A_{\jv}$,
the \emph{reduced-constant complex} $B_{\jv}$, 
and its \emph{shifted dual} $\Lambda_{\jv}$:
\begin{equation}\label{eq:objects-intro}
\begin{gathered}
A_{\jv} :=R\pi_*\W_{\jv},\qquad
B_{\jv} :=\Cone(V\otimes\OO\longrightarrow A_{\jv}),\qquad
\Lambda_{\jv} :=B_{\jv}^{\vee}[-1].
\end{gathered}
\end{equation}
The effect of taking the cone is that the constant subspace $V$ is removed. 
The universal scalar \emph{derived full period map}, defined in
Section~\ref{sec:universal-derived-period}, provides the
canonical homotopy-fiber description of $B_{\jv}$ and
recovers the dual topological comparison map
\[
\alpha_{\jv}:\Lambda_{\jv}\longrightarrow(\HH\otimes V)^{\vee},
\qquad
\HH=R^1\pi_*\Z\otimes\OO.
\]
The above objects live over the moduli space $\M$.
On the homology-matching cover $\matchcover$ of
Section~\ref{sec:neighborhood}, we fix profiles $\jv$ on the left
and $\kv$ on the right.

We have left and right ordinary topological systems $\HH_L, \HH_R$, 
and a pairing between them. 
Together with $\alpha_{\jv}$ and $\alpha_{\kv}^{\vee}$,
this gives
$H:\Lambda_L\longrightarrow\Lambda_R^{\vee}$. The
\emph{paired cone} $\mathscr C_{\jv,\kv}$ is then defined as:
\[
\mathscr C_{\jv,\kv}=\Cone(H)[-1].
\]
This complex has a canonical determinant section.
Using the {Borel--Weil--Bott} theorem, we identify this section
with a unique spinor-valued tensor
$\bmu_{\jv,\kv}$ in the bundle \eqref{eq:mu-tensor}.
These tensors are weighted, depending on their charge $J(\kv)$, 
cf. \eqref{eq:phase-weight},
and then added up over all equal-charge pairs of profiles 
to form our measure $\muhat$ in \eqref{eq:mu-q}.

\begin{theorem}[Geometric measure]\label{thm:main}
Assume
\begin{equation}\label{eq:stable-range}
g\geq0,\qquad r\geq0,\qquad n\geq0,\qquad 2g-2+n+2r>0.
\end{equation}
Choose the $2r$ Ramond labels independently on each side of the common
set of $n+2r$ labels. For every equal-charge pair of profiles, the paired cone
$\mathscr C_{\jv,\kv}$ has locally the form
\begin{equation}\label{eq:odd-normal-intro}
[\Pi\OO^m\xrightarrow{d}\Pi\OO^m]
\quad\text{in degrees }0,1.
\end{equation}
Its canonical Berezinian section is $\det d$. After the Mumford
identification and multilinear assembly over the quotient
Grassmannians, these Berezinian sections define regular spinor coefficients
(or a scalar coefficient when $r=0$).

With the conventions of
Sections~\ref{sec:normalization} (conjugate residue phase)
and~\ref{comparison} (exterior duality, \eqref{eq:global-complementary-duality}), the
normalized equal-charge sum defines the spinor-valued geometric measure 
\begin{equation}\label{eq:main-tensor}
\muhat\in\Gamma\left({\matchcover},
(K_{\M}\boxt K_{\M^c})\otimes\mathscr E_{\ext}^{\vee}\right).
\end{equation}
Here $\mathscr E_{\ext}$ is the coefficient bundle defined in
\eqref{eq:external-bundle}.

The geometric measure decomposes canonically as $\widehat\mu=\widehat\mu^{[0]}+\widehat\mu^{[1]}$,
where $\widehat\mu^{[\epsilon]}$ is the sum of the terms of charge $q\equiv 5r+\epsilon\pmod 2$. 
The sum $\muhat$ and each summand $\widehat\mu^{[\epsilon]}$ are regular on the entire homology-matching 
cover \(\mathfrak H\), are invariant under the diagonal spacetime \(\operatorname{Spin}(10)\) action, 
and are independent of the auxiliary target polarization. 
For $r=0$ the coefficient is scalar,
the Ward identities are tautological, and the regularity assertion 
holds for both even- and odd-spin components. 
\end{theorem}

The construction remains regular even when a constrained matter
complex $A_{\jv}$ has nonzero cohomology at every point. 
For $r\geq1$, on the good locus the covariance proof uses a rank-$2r$
maximal isotropic subbundle
\[
K\subset\EE_L\oplus\EE_R,
\qquad
\EE_a=\bigoplus_i\ell_{a,i},
\]
for the form $q_L\oplus(-q_R)$. It is obtained by matching ordinary
periods and taking the resulting residues. Its top exterior tensor,
with target coefficients, accounts for all equal-charge sectors.
The mixed ordinary/residue blocks are essential for the full
odd-moduli dependence of $K$.

\begin{proposition}[Failure of the balanced projection]
\label{prop:counter-intro}
In genus two with two Ramond punctures, there are four-odd-parameter
families on which the separately balanced component of $\muhat$
fails a spacetime spin Ward identity. The first nonzero obstruction
in the example of Section~\ref{sec:quartic} has odd bidegree $(2,2)$.
\end{proposition}


The tree-level case with only NS punctures, i.e. $g=0, r=0$, 
is studied in detail in \cite{CGV24}, including comparison
with physical vertex-operator correlators.

\section*{Acknowledgements}

The author is grateful to Edward Witten 
for explaining the properties that the measure is supposed to have;
to Nadia Ott for our collaboration on Ramond periods and for pointing out
the need for a relative proof of the comparison in
Section~\ref{sec:good-period-sequence}; and to 
Mauricio Correa, Jacques Distler, Sam Grushevsky, Simone Noja and Eric Sharpe,
for very helpful discussions.

The research presented here was partially supported by NSF grant DMS--2401422,
\emph{Geometry and Strings}, and by NSF grant DMS--2244978,
\emph{FRG: New Birational Invariants}.

Several rounds of adversarial critiques by ChatGPT, and one by DeepSeek, 
helped eliminate many inaccuracies 
and allowed simplifications and improvements of some of the proofs.
In particular, both AI's suggested a more careful discussion of the 
various signs and numerical coefficients, and provided some text toward that end.
Amusingly, each claimed that the other's proposed fix was erroneous.
After some more back-and-forth till convergence, 
I added Subsection \ref{comparison} and Remark \ref{normalization},
both contributed by ChatGPT. Some of the physics-oriented Sections 12 and 13
was also provided by ChatGPT. A colleague who read a first draft of this work
then ran it by Claude, which provided a number of further useful suggestions.
The rest of the work is mine.

\section{Geometric conventions}

\subsection{Punctured supercurves} \label{Punctured supercurves}

Let $\M=\M_{g,n,2r}$, with $g,n,r$ in the stable range \eqref{eq:stable-range}.
We work on smooth analytic charts of this superstack. Write
$\pi:\X\to\M$ for its universal curve, $\D$ for its rank-$0|1$
superconformal distribution, and $\omega$ for its odd relative
dualizing line bundle. The labelled Ramond divisors are
$R_1,\ldots,R_{2r}$. For a pair of curves, fix one ordered set $I$ of
labels and specify the subsets $R_L,R_R\subset I$ of Ramond labels
on the two sides; the remaining labels on each side are NS. The common
index $1,\ldots,2r$ in chiral formulas enumerates the relevant subset
in its induced order. For example, $j_1$ and $k_1$ refer to the first
Ramond label on their respective sides, which may be different labels.

An NS puncture is a marked superpoint, or, in a family, a section $s_a$.
Its superconformally associated relative Cartier divisor $P_a$ has
dimension $0|1$; in centered superconformal coordinates $z,\theta$, it is $z=0$.
Put $R=\sum_iR_i$ and $P=\sum_aP_a$. All marked divisors are disjoint.

A closed bosonic point of $\M$ consists of
\begin{equation}\label{eq:spin-data}
(C,D_{NS},D_R,L),\qquad
D_{NS}=q_1+\cdots+q_n,\quad
D_R=p_1+\cdots+p_{2r},\quad
L^{\otimes2}\simeq K_C(D_R),
\end{equation}
with reduced disjoint marked divisors and stable underlying pointed curve. 
Here $D_{NS}$ denotes the reduced NS divisor, 
while $D_R$ denotes the reduced Ramond divisor. We have:
\begin{equation}\label{eq:split-structure}
\OO_X=\OO_C\oplus\Pi L,\qquad
\deg L=g-1+r,\qquad
\chi(L)=r.
\end{equation}
We use the symbol $\Pi$ to denote a change of parity.

\subsection{Ramond sign line bundles}
\label{sec:sign-lines}

Near a Ramond divisor there are coordinates with
\[
{\mathscr D}_\theta=\partial_\theta+z\theta\partial_z,\qquad
R_i=\{z=0\}.
\]
Along $R_i$, a superconformal coordinate change has
$\theta'=\epsilon\theta+\tau$, where $\epsilon=\pm1$ and $\tau$
is pulled back from the base. Relative differentiation gives
$d\theta'=\epsilon d\theta$.

Our parity convention is that relative differentiation is even, so if $\theta$ is odd, so is $d\theta$.
We let $Z^1_{R_i/\M}$ denote the sheaf of closed relative holomorphic one-forms on the $i$-th Ramond divisor.
In local coordinates, a section of $Z^1_{R_i/\M}$ is $f d\theta$, where $f$ is pulled back from the base.
Define the even sign line bundle $\ell_i$ by
\begin{equation}\label{eq:sign-lines}
\pi_*Z^1_{R_i/\M}=\Pi\ell_i.
\end{equation}
It comes with a given quadratic trivialization
$q_{\ell_i}: \ell_i^{\otimes2}\simeq\OO$.
On a split fiber, $\ell_i=L|_{p_i}$, with its square trivialized by
the residue of $L^2\simeq K_C(D)$. These lines appear in \cite[Section 2.1]{DO24}
as the individual summands of the odd period bundle.

We use the global notation
\begin{equation}\label{eq:residue-bundle}
\EE=\bigoplus_{i=1}^{2r}\ell_i,
\qquad
q_{\EE}=\bigoplus_i q_{\ell_i}.
\end{equation}

\subsection{The full period map}
\label{sec:full-period-map}

Let $T$ be a smooth superbase carrying a family
$\pi:\X\to T$ of punctured super Riemann surfaces. We use
$Z^1_{\X/T}$ for the sheaf of closed relative holomorphic
one-forms, regarded as a module over $\pi^{-1}\OO_T$.
The ordinary cohomology bundle and the Ramond residue bundle are
\[
\HH=R^1\pi_*\Z\otimes_{\Z}\OO_T,
\qquad \EE=\bigoplus_i\ell_i.
\]
Witten defined the ordinary and Ramond periods of closed holomorphic
one-forms \cite[Sections~2 and~4]{Witten15}.
The resulting unnormalized period map for families was formulated using the relative
extended Berezinian in \cite[Section~3, equation~(14)]{DO24}. We use closed
relative one-forms here because the relative Poincar\'e sequence also
supplies the derived period map of Section~\ref{sec:universal-derived-period}.
The comparison of the two descriptions is proved in
Section~\ref{sec:good-period-sequence}.

Put $\scrZ=\pi_*Z^1_{\X/T}$. The ordinary cohomology class of a
closed relative form defines $p:\scrZ\to\HH$, and its Ramond
restrictions define $w^{\mathrm{raw}}:\scrZ\to\Pi\EE$.
Together they give the \emph{full raw period map}
\begin{equation}\label{eq:period-maps}
\PP^{\mathrm{raw}}=(p,w^{\mathrm{raw}}):
\scrZ\longrightarrow\HH\oplus\Pi\EE.
\end{equation}
(Analogues of $w^\mathrm{raw}$ and $\PP^\mathrm{raw}$ have appeared previously 
in \cite[cf. Section 3, pp. 10–11, App. C, and  (14), p. 11]{DO24}.)

The ordinary cohomology class is obtained from  the
relative holomorphic Poincar\'e sequence. The $i$th residue is the
restriction of the form to $R_i$. 
For the left and right chiral curves we use
$w_L=w_L^{\mathrm{raw}}$ and $w_R=i\,w_R^{\mathrm{raw}}$,
as specified in \eqref{eq:right-phase}. The charge-dependent
coefficient weight $\epsilon_q$ is defined in
\eqref{eq:phase-weight}.
We write $\PP=(p,w)$ for the resulting full period map.

We will see in Section~\ref{sec:good-period-sequence}
that on the good locus, $\scrZ$ is a bundle of rank $g|r$ and 
$\PP$ is the inclusion of a maximal isotropic subbundle 
with respect to the natural symplectic form on $\HH\oplus\Pi\EE.$ 
In order to construct our measure, we need a well-behaved extension 
from the good locus to the full moduli space.
That role will be played by the {\emph{derived}} full period map of
Section~\ref{sec:universal-derived-period}.

\subsection{Complexes, parity, and exterior ordering} \label{order}

For complexes we use cohomological indexing, $H^a(E[k])=H^{a+k}(E)$, and
\[
\Ber(E^\bullet)=\bigotimes_a\Ber(E^a)^{(-1)^a}.
\]
We work with complexes and chain maps, or equivalently 
in a dg enhancement of the derived category, 
so that mapping cones and the maps between them induced by commutative diagrams 
are defined functorially up to coherent homotopy.
Duals and tensor products are always taken in the graded sense. 
For an ordinary rank-$m$ bundle $F$, 
the underlying line bundle of $\Ber(\Pi F)$ is
$(\det F)^{-1}$ and its parity is $m\bmod2$.

Factors associated to punctures are ordered with the left factors
before the right factors. Within a homogeneous matrix, even basis
vectors precede odd basis vectors. The determinant isomorphisms for
exact sequences use subobjects before quotients.

\subsection{The homology-matching cover}
\label{sec:neighborhood}

Write $\M_L,\M_R$ for the chiral moduli spaces with the specified label
types and $\M_R^c$ for the conjugate right space. For equal counts we
abbreviate these factors to $\M$ and $\M^c$, using the separate chiral
enumerations above. Put $\HH_\Z=R^1\pi_*\Z$ on each factor. On
$\M_L\times\M_R^c$ take the locally constant
isomorphism cover
\begin{equation}\label{eq:homology-cover}
\mathfrak H=\Isom_{\mathrm{int}}
\bigl(p_1^{-1}\HH_\Z,p_2^{-1}\HH_\Z^c\bigr).
\end{equation}
The data of a point of $\mathfrak H$ includes the matching 
$\kappa: p_1^{-1}\HH_\Z \cong p_2^{-1}\HH_\Z^c$.
Only matchings compatible with the intersection form are included.
We will spell out the intersection forms in \eqref{pairing} below.

The lifted quasi-diagonal consists of pairs whose underlying pointed
bosonic curves are identified antiholomorphically in a way inducing
$\kappa$. This identification preserves the labels of the reduced points
after forgetting their types. The two generalized spin structures satisfy
$L_a^2\simeq K_{C_a}(D_{R,a})$ for their respective Ramond divisors.
Only the cohomology of the compact curves enters the matching. 

A point of the lifted quasi-diagonal thus includes the matching induced by
a specified antiholomorphic identification of pointed curves. Different
identifications of the same pair may induce different matchings.

Over $\matchcover$, we have the two local systems
\[
\mathbb H_{L,\mathbb Z}
= p_1^{-1}R^1\pi_{L*}\mathbb Z,
\qquad
\mathbb H_{R,\mathbb Z}
= p_2^{-1}R^1\pi_{R*}\mathbb Z,
\]
and the tautological identification
\[
\kappa:\mathbb H_{L,\mathbb Z}
\xrightarrow{\sim}\mathbb H_{R,\mathbb Z}.
\]
This identification is symplectic when the right intersection form is transported with the reversed orientation.
We denote their common complexified bundle by $\mathbb H$. 
This bundle is not globally trivial. 
When using period matrices, we choose a local flat symplectic frame of $\mathbb H$; 
all intrinsic constructions are independent of that choice.

A word about the  orientations. 
If \(C^c\) is the conjugate Riemann surface of \(C\), 
then the underlying smooth surface is the same, 
but its complex orientation is reversed.
Therefore, under the natural identification of their integral cohomology groups,
\[
\langle a,b\rangle_{C^c}
=-\langle a,b\rangle_C.
\]
Thus, we define the transported intersection pairing on the right by
\[
\langle a,b\rangle_R^{\mathrm{tr}}
:=-\langle a,b\rangle_R.
\]

Over a point $(X_L,X_R)$, 
consider the integral first-cohomology lattices of the two underlying curves: 
\[
H_L=H^1(C_L,\mathbb Z),\qquad
H_R=H^1(C_R,\mathbb Z).
\]
The fiber of \(\mathfrak H\) consists of the  identifications
\[
\kappa:H_L\xrightarrow{\sim}H_R
\]
that are compatible with the intersection form:
\begin{equation}  \label{pairing}
\langle\kappa a,\kappa b\rangle_R^{\mathrm{tr}}
=-\langle\kappa a,\kappa b\rangle_R
=\langle a,b\rangle_L.
\end{equation}
So we can equivalently call \(\kappa\) antisymplectic with respect to the original pairing, 
or symplectic with respect to the transported pairing.

Given \(\kappa\), we can pair holomorphic differentials on the two reduced curves using the intersection form.
Writing \(\kappa_{\mathbb C}\) for the complexified identification, define
\[
B_\kappa:
H^0(C_L,K_{C_L})\times H^0(C_R,K_{C_R})
\longrightarrow\mathbb C
\]
by
\[
B_\kappa(\omega_L,\omega_R)
=
\left\langle
\kappa_{\mathbb C}[\omega_L],[\omega_R]
\right\rangle_{\mathrm{int}}.
\]

This is the ordinary Hodge pairing. 
(Here “ordinary” refers to cohomology of the reduced bosonic curves
and their usual holomorphic differentials.)
The pairing is nondegenerate if the induced map
\[
H^0(C_L,K_{C_L})
\longrightarrow H^0(C_R,K_{C_R})^\vee
\]
is an isomorphism; equivalently, its \(g\times g\) matrix has nonzero determinant.
On the lifted quasi-diagonal, the holomorphic differentials on the right 
correspond to the complex conjugates of those on the left. 
The pairing therefore becomes a non-zero multiple of the familiar positive Hodge pairing
\[
(\omega,\eta)\longmapsto
i\int_C\omega\wedge\overline\eta.
\]

\begin{lemma}[Transversality on the matching cover]
The reduced Hodge pairing $B_\kappa$ is perfect at every point of $\matchcover$.
\end{lemma}
\begin{proof}
On either curve let $Q(a,b)=\int a\wedge b$ and $h(a,b)=iQ(a,\bar b)$.
The Riemann bilinear relations make $H^{1,0}$ Lagrangian for $Q$
and positive definite for $h$. The real matching $\kappa$ satisfies
\eqref{pairing}, so $h_R(\kappa a,\kappa a)=-h_L(a,a)$.
Thus $\kappa H^{1,0}(C_L)$ and $H^{1,0}(C_R)$ have zero intersection.
If $\omega$ is in the left kernel of $B_\kappa$, then $\kappa[\omega]$
lies in the $Q_R$-orthogonal of $H^{1,0}(C_R)$, which is
$H^{1,0}(C_R)$ itself. Hence $\omega=0$, and equality of the
dimensions proves the assertion, including $g=0$.
\end{proof}
Since the condition applies to the reduction, the domain of the
construction is the entire cover. The paired cone uses the tautological 
matching on this cover. For a
fixed pair of curves the matching enters the Hodge factor in
\eqref{eq:reduced-expression}; choosing a local sheet specifies that
factor.

\section{The constrained matter complex} \label{constrained}

\subsection{Quotient parameters and constraints}

Fix $(V,h_V)$ and write $\Delta_V=\det V$. For a profile $\jv$ put
\[
G_{\jv}=\prod_{i=1}^{2r}\Gr_{5-j_i}(V).
\]
(The Grassmannians are purely even.) 
Let \(T=\mathfrak M\times G_{\mathbf j}\). 
We denote the universal supercurve pulled back to \(T\) again by \(\pi:\mathcal X\to T\), 
and the inclusions of its Ramond divisors by \(i_i:R_i\hookrightarrow\mathcal X\). 
(More generally, pullbacks from $\M$ to $T$ will be 
understood implicitly and will usually not be indicated explicitly.)
On the $i$th factor there is a universal sequence
\[
0\longrightarrow V_i\longrightarrow V\otimes\OO
\longrightarrow Q_i\longrightarrow0,
\qquad
\rk Q_i=j_i.
\]

\begin{definition}\label{def:W}
The \emph{constrained matter sheaf} $\W_{\jv}$ is defined by the exact sequence 
of \(\pi^{-1}\mathcal O_T\)-modules on \(\mathcal X\):
\begin{equation}\label{eq:W-sequence}
0\longrightarrow\W_{\jv}\longrightarrow\OO_{\X}\otimes V
\xrightarrow{\rho_{\jv}}
\bigoplus_i i_{i*}Z^1_{R_i/T}\otimes Q_i
\longrightarrow0,
\end{equation}
where $\rho_{\jv}$ is the composition of restriction, relative differentiation, and
projection onto $Q_i$.
\end{definition}

For $f=a(z)+\theta b(z)$, the quotient is
$d\theta\otimes[b(0)]$. Thus the condition defining $\W_{\jv}$ is precisely that
$\partial_\theta f$ take values in $V_i$ at the Ramond divisor.
Define
\begin{equation}\label{eq:Qhat}
\Qhat_{\jv}=\bigoplus_i\ell_i\otimes Q_i,
\qquad
\Q_{\jv}=\Pi\Qhat_{\jv},
\qquad
P_{\jv}:\EE\otimes V\longrightarrow\Qhat_{\jv}.
\end{equation}
(The $Q_i$ and $\Qhat_{\jv}$ are even; $\Q_{\jv}$ is odd.)

The ordinary period component of the full period map is unchanged
by the quotient profile; its Ramond component is projected to the
chosen quotients. In the notation of Section~\ref{sec:full-period-map},
put
\begin{equation}\label{eq:constrained-full-period}
\begin{aligned}
\PP_V&:=\PP\otimes 1_V:
\scrZ\otimes V\longrightarrow
(\HH\otimes V)\oplus\Pi(\EE\otimes V),\\
\PP_{\jv,V}&:=(p\otimes1_V,\,\Pi P_{\jv}\circ
(w\otimes1_V)):\scrZ\otimes V\longrightarrow
(\HH\otimes V)\oplus\Pi\Qhat_{\jv}.
\end{aligned}
\end{equation}
These maps are defined as morphisms of sheaves on the parameter space.

\begin{proposition}\label{prop:perfect}
Sequence \eqref{eq:W-sequence} is exact as a sequence of modules over
the base. It is compatible with base change and Ramond coordinate
changes. The \emph{constrained matter complex}, defined as the derived pushforward:
\[
A_{\jv}=R\pi_*\W_{\jv},
\]
is perfect of Tor-amplitude contained in $[0,1]$.
\end{proposition}

\begin{proof}
Exactness boils down to surjectivity of $\rho_{\jv}$,
which follows from the definition \eqref{eq:sign-lines}.
The sequence is
locally split as a sequence of base modules, so it remains exact
after arbitrary base change.

Since the Ramond lines are affine, 
the quotient has derived pushforward $\Q_{\jv}$ in degree zero.
The resulting triangle (of perfect complexes of \(\mathcal O_T\)-modules on \(T\)) is
\begin{equation}\label{eq:matter-triangle}
A_{\jv}\longrightarrow R\pi_*\OO_{\X}\otimes V
\longrightarrow\Q_{\jv}\longrightarrow A_{\jv}[1].
\end{equation}

The second term is perfect of amplitude $[0,1]$. If it is represented
by $[E^0\to E^1]$, its fiber over $\Q_{\jv}[0]$ is represented by
$[E^0\to E^1\oplus\Q_{\jv}]$. This proves both the amplitude
assertion and compatibility with derived base change.
\end{proof}

\begin{remark}
Over a superbase, the example of $[\OO\xrightarrow{\theta_1\theta_2}\OO]$
shows that constancy of rank does not imply local freeness of the cokernel.
Instead, here and elsewhere, we prove local freeness by cancellation of
invertible blocks in perfect complexes. 
\end{remark}

\subsection{Split fibers and charge}

\begin{proposition}\label{prop:F}
At a split point \eqref{eq:spin-data},
\begin{equation}\label{eq:W-split}
\W_{\jv}=(\OO_C\otimes V)\oplus\Pi F_{L,\jv},
\end{equation}
where the \emph{odd matter bundle} $F_{L,\jv}$ is the rank-five
vector bundle defined by
\begin{equation}\label{eq:F-sequence}
0\longrightarrow F_{L,\jv}\longrightarrow L\otimes V
\longrightarrow\bigoplus_iL_{p_i}\otimes Q_i\longrightarrow0.
\end{equation}
It satisfies
\begin{equation}\label{eq:F-Euler}
\deg F_{L,\jv}=5(g-1+r)-J(\jv),
\qquad
\chi(F_{L,\jv})=s-J(\jv),
\end{equation}
where as in \eqref{eq:charge}, $s:=5r$.
\end{proposition}

\begin{proof}
The derivative constraint acts only on the odd coefficient in
$\OO_C\oplus\Pi L$. At $p_i$ the elementary modification multiplies
$j_i$ of the local generators by the local equation of $p_i$. The kernel
is locally free and its degree drops by $j_i$. Riemann--Roch gives
\eqref{eq:F-Euler}.
\end{proof}

The odd matter bundle $F_{L,\jv}$ has Euler characteristic zero
for a balanced profile. For a pair of equal-charge profiles, the left
and right odd matter bundles have the same Euler characteristic;
this is the condition needed for the paired determinant below.

\section{Reduced constants and topological comparison}

\subsection{Removing constants} \label{Removing constants}

For a constant $f$, $\partial_\theta f =0.$
Therefore, for every family over $T$, the constant functions give a
map $u:V\otimes\OO_T\to A_{\jv}$ to the constrained matter complex
of Section~3. Define
\begin{equation}\label{eq:B-Lambda}
B_{\jv}=\Cone(u),
\qquad
\Lambda_{\jv}=B_{\jv}^{\vee}[-1].
\end{equation}
Both complexes are perfect of amplitude $[0,1]$. 
Indeed, at every closed point, the five constant functions 
give linearly independent elements of \(H^0(A_{\mathbf j})\). 
Therefore, with the $E^i$ as in the proof of Proposition \ref{prop:perfect}, 
the lifted map \(V\otimes\mathcal O_T\to E^0\) 
has a \(5\times5\) minor invertible in the local ring, 
so its image is locally a direct summand of \(E^0\). 
Since the differential \(E^0\to E^1\) vanishes on this summand, 
the mapping cone contains the contractible complex 
\([V\otimes\mathcal O_T\xrightarrow{\mathrm{id}}V\otimes\mathcal O_T]\), 
which can be cancelled. What remains is a two-term complex in degrees \(0,1\), 
representing \(B_{\mathbf j}\).
Dualizing and shifting gives the assertion for $\Lambda_{\jv}$.

At a split point, write $F=F_{L,\jv}$ for the odd matter bundle
of \eqref{eq:F-sequence}. Then
\begin{align}
H^0(A_{\mathbf j})
&=V\oplus\Pi H^0(C,F),\notag\\
H^1(A_{\mathbf j})
&=(H^1(C,\mathcal O_C)\otimes V)
  \oplus\Pi H^1(C,F), \notag\\
H^0(B_{\jv})&=\Pi H^0(F),\notag\\
H^1(B_{\jv})&=(H^1(\OO_C)\otimes V)\oplus\Pi H^1(F),
\label{eq:B-fiber}\\
H^0(\Lambda_{\jv})&=(H^0(K_C)\otimes V^{\vee})
\oplus\Pi H^1(F)^{\vee},\notag\\
H^1(\Lambda_{\jv})&=\Pi H^0(F)^{\vee}.
\label{eq:Lambda-fiber}
\end{align}

\subsection{The derived full period map}
\label{sec:universal-derived-period}

We begin with the scalar construction, which depends only on the
punctured supercurve. Let
\[
\underline\C_{\X/T}:=\pi^{-1}\OO_T,
\qquad
K_{\C}:=R\pi_*\underline\C_{\X/T},
\qquad
T_{\C}:=\Cone(\OO_T\longrightarrow K_{\C}),
\qquad
D_{\C}:=R\pi_*Z^1_{\X/T}.
\]
The sheaf $\underline\C_{\X/T}$ consists of functions constant
in the relative directions, with coefficients in the base.
The relative holomorphic Poincar\'e sequence
\[
0\longrightarrow\underline\C_{\X/T}
\longrightarrow\OO_{\X}\xrightarrow{d}Z^1_{\X/T}
\longrightarrow0
\]
gives a connecting morphism
$D_{\C}\to K_{\C}[1]$. Composing with the natural map
$K_{\C}[1]\to T_{\C}[1]$, we get
\[
\partial_{\C}:D_{\C}\longrightarrow T_{\C}[1].
\]
On the other hand, restriction of closed forms to the Ramond divisors, 
followed by $R\pi_*$, gives the derived Ramond-residue map
\[
q_{\C}:D_{\C}\longrightarrow\Pi\EE.
\]
Indeed, $R\pi_*\bigl(\bigoplus_i i_{i*}Z^1_{R_i/T}\bigr)$
is the bundle $\Pi\EE$ in degree zero. We define the
\emph{universal scalar derived full period map} 
to be the combination of these two maps;
\begin{equation}\label{eq:universal-derived-period}
{\displaystyle
\PP^{\mathrm{der}}:=(\partial_{\C},q_{\C}):
R\pi_*Z^1_{\X/T}\longrightarrow
T_{\C}[1]\oplus\Pi\EE.}
\end{equation}
This is a refinement of the scalar full period map of
\eqref{eq:period-maps}: on degree-zero cohomology, its two
components are the ordinary period map $p$ and the residue
map $w^{\mathrm{raw}}$.

Next, we make this depend on the five-dimensional target polarization $V$
and on the profile $\jv$. We define:
\[
V_T=\OO_T\otimes V,\qquad
K_V=K_{\C}\otimes V,\qquad
T_V=T_{\C}\otimes V,\qquad
D_V=D_{\C}\otimes V.
\]
For each profile $\jv$, tensor \eqref{eq:universal-derived-period}
with $V$ and apply the projection $P_{\jv}$ of
\eqref{eq:Qhat} to the residue component. This defines the
\emph{derived constrained full period map}
\begin{equation}\label{eq:derived-constrained-full-period}
{\displaystyle
\begin{aligned}
\PP^{\mathrm{der}}_{\jv,V}
&=(\partial_{\C}\otimes1_V,
\,\Pi P_{\jv}\circ(q_{\C}\otimes1_V)):\\
D_V&\longrightarrow T_V[1]\oplus\Pi\Qhat_{\jv}.
\end{aligned}}
\end{equation}
For $\jv=\mathbf0$ the residue target is zero, so the
second component is the unconstrained derived ordinary period map
$\partial_V=\partial_{\C}\otimes1_V$.

\subsection{The canonical full-period homotopy fiber}
\label{sec:global-period-fiber}

Our next result relates the complex $B_{\jv}$ of section \ref{Removing constants}
to the derived constrained full period map $\PP^{\mathrm{der}}_{\jv,V}$ 
of section \ref{sec:universal-derived-period}.
\begin{proposition}[Period-fiber description]
\label{prop:global-period-fiber}
For every quotient profile $\jv$ there is a natural equivalence
\begin{equation}\label{eq:global-period-fiber}
B_{\jv}\simeq\Fib(\PP^{\mathrm{der}}_{\jv,V})
:=\Cone(\PP^{\mathrm{der}}_{\jv,V})[-1].
\end{equation}
Under this equivalence, the map
$T_V\to B_{\jv}$ induced by the inclusion of relatively constant
functions is the inclusion of $T_V$ into 
$T_V\oplus(\Pi\Qhat_{\jv})[-1]$,
composed with the canonical map of
$T_V\oplus(\Pi\Qhat_{\jv})[-1]$ to the homotopy fiber.
All these maps are compatible with pullback of families and quotient
parameters.
\end{proposition}

\begin{proof}
The map
\[
T_V\to B_{\jv}
\]
is obtained by applying cones to
\[
K_V \to A_{\jv},
\]
which in turn is obtained by applying $R\pi_*$ to 
the inclusion of constants
\[
\underline\C_{\X/T} \otimes V \to \W_{\jv}
\]
into the constrained matter complex $\W_{\jv}$.

Set $\mathcal F=\OO_{\X}\otimes V$,
$\mathcal Z=Z^1_{\X/T}\otimes V$, $\underline V_{\X/T}=\pi^{-1}V_T$, and
\[
\mathcal R_{\jv}=
\bigoplus_i i_{i*}Z^1_{R_i/T}\otimes Q_i, \qquad
r_{\jv}: \mathcal Z \to \mathcal R_{\jv}.
\]
The Ramond derivative restriction defining $\W_{\jv}$ factors
on the universal curve as
\[
\mathcal F\xrightarrow{d}\mathcal Z 
\xrightarrow{r_{\jv}}\mathcal R_{\jv}.
\]
Put
\begin{equation}\label{eq:Z1-constrained}
Z^1_{\jv}:=\ker(r_{\jv}).
\end{equation}
The Poincar\'e lemma gives
\[
0 \to {\underline V}_{\X/T} \to \mathcal F \to \mathcal Z \to 0,
\]
and, combining with the Ramond derivative restriction, this becomes
\[
0 \to {\underline V}_{\X/T} \to \W_{\jv}
 \to Z^1_{\jv} \to 0.
\]
These two sequences fit together:
\begin{equation}\label{eq:Poincare-diagram}
\begin{array}{ccccccccc}
&&&&0 && 0\\
&&&&\downarrow&&\downarrow&&\\
0&\to&\underline V_{\X/T}&\to&\W_{\jv}
 &\xrightarrow{d}&Z^1_{\jv}&\to&0\\
&&\Vert&&\downarrow&&\downarrow&&\\
0&\to&\underline V_{\X/T}&\to&\OO_{\X}\otimes V
 &\xrightarrow{d}&Z^1_{\X/T}\otimes V&\to&0\\
&&&&\downarrow&&\downarrow&&\\
&&&&\mathcal R_{\jv} &=& \mathcal R_{\jv}.\\
&&&&\downarrow&&\downarrow&&\\
&&&&0 && 0.
\end{array}
\end{equation}
Note that the bottom row is the case $\jv=0$ of the top row.

First consider $\jv=\mathbf0$. Applying $R\pi_*$ to 
the lower row gives a triangle
\[
K_V\longrightarrow R\pi_*\mathcal F\longrightarrow D_V
\longrightarrow K_V[1].
\]
The constants $V_T$ map to $K_V$ and therefore also to $R\pi_*\mathcal F$.
Taking cones over these maps gives the canonical distinguished triangle
\[
T_V\longrightarrow B_{\mathbf0}\longrightarrow D_V
\xrightarrow{\partial_V}T_V[1].
\]
Hence
\begin{equation}\label{eq:B0-derived-fiber}
B_{\mathbf0}\simeq\Fib(\partial_V),
\end{equation}
with the map $T_V\to B_{\mathbf0}$ as in the proposition.

For general $\jv$, taking the derived pushforward of the left column in
\eqref{eq:Poincare-diagram} 
and removing the common constants $V_T$ yields the triangle
\[
B_{\jv}\longrightarrow B_{\mathbf0}
\longrightarrow\Pi\Qhat_{\jv}\longrightarrow B_{\jv}[1].
\]
The map $B_{\mathbf0} \to \Pi\Qhat_{\jv}$  factors
canonically through $\Pi P_{\jv}\circ(q_{\C}\otimes1_V): D_V\to\Pi\Qhat_{\jv}$.
Taking the successive homotopy fibers and using the commutativity of \eqref{eq:Poincare-diagram}
gives
\[
\begin{aligned}
B_{\jv}&\simeq
\Fib(B_{\mathbf0} \longrightarrow\Pi\Qhat_{\jv}) \\
&\simeq
\Fib\bigl(\Fib(D_V\xrightarrow{\partial_V}T_V[1])
\longrightarrow\Pi\Qhat_{\jv}\bigr)\\
&\simeq\Fib\left(D_V\xrightarrow{\PP^{\mathrm{der}}_{\jv,V}}
T_V[1]\oplus\Pi\Qhat_{\jv}\right).
\end{aligned}
\]
In particular, the map from $T_V$
into the second fiber passes to the third using the vanishing
of the Ramond derivative of a relatively constant function.
Under the final identification it is the map from the first
summand of $T_V\oplus(\Pi\Qhat_{\jv})[-1]$ into the full fiber.
This is the morphism $T_V\to B_{\jv}$ defined by
$\underline V_{\X/T}\to\W_{\jv}$.
\end{proof}

\subsection{The dual topological comparison map}

The cohomology sheaves of the topological complex are
\[
H^0(K_V)=V_T,\qquad
H^1(K_V)=\HH\otimes V,\qquad
H^2(K_V)=V_T.
\]
Thus $T_V$ has cohomology $\HH\otimes V$ in degree one and
$V_T$ in degree two. Its truncation gives the \emph{topological comparison map}:
\begin{equation}\label{eq:top-map}
t_{\jv}:(\HH\otimes V)[-1]=\tau_{\leq1}T_V
\longrightarrow T_V\longrightarrow B_{\jv}.
\end{equation}
The second arrow is the canonical map in
Proposition~\ref{prop:global-period-fiber}.
Duality and a shift by $[-1]$ give the \emph{dual topological comparison map}:
\begin{equation}\label{eq:alpha}
\alpha_{\jv}:= t_{\jv}^{\vee}[-1]:\Lambda_{\jv}\longrightarrow
(\HH\otimes V)^{\vee}.
\end{equation}
The left and right versions of this map will be combined, 
using the intersection pairing on ordinary cohomology, 
to define the paired cone.

\begin{proposition}\label{prop:alpha}
The dual topological comparison map \eqref{eq:alpha} is compatible with base
change and with automorphisms of the punctured family. At a split
point, its even part is dual to
\[
H^1(C,\C)\otimes V\longrightarrow
H^1(C,\OO_C)\otimes V,
\]
and its odd part is zero.
\end{proposition}

\begin{proof}
The assertion follows from the natural inclusions of constants,
functorial cones, canonical truncation, and perfect duality. At a
split point the constant inclusion factors through
$\OO_C\otimes V$. The identification of the even part follows from Serre duality. 
\end{proof}

\subsection{Conjugate period normalization}
\label{sec:normalization}

Our goal is to combine the left and right constrained matter complexes
$A_{\jv}$ and $A_{\kv}^c$ into a single object 
whose Berezinian will define the measure. 
The difficulty is that the two curves may have unrelated spin structures and Ramond data, 
so there is no natural way to pair their fermionic zero modes directly. 
Ordinary topological cohomology, however, is independent of the spin structures. 
The homology matching introduced in Section \ref{sec:neighborhood} 
allows us to identify the two ordinary cohomology systems, 
and the dual topological comparison maps constructed above 
relate each matter complex to this common system. 
We can therefore pair the two complexes through ordinary topology, 
without identifying their spin structures or Ramond residues. 
The paired cone $\mathscr C_{\jv,\kv}$, the shifted cone of this
pairing, will be the central object in our construction.

The normalization of this pairing is important for more than bookkeeping. 
The super Riemann bilinear relations, recalled below, 
will allow us to identify the Ramond residue data of period-matched pairs 
with a maximal isotropic subbundle. 
This is the key to establishing spacetime spin invariance of the resulting measure, 
which we do in section \ref{sec:clifford}. 
To obtain the appropriate quadratic form on the combined residue space, 
we must carefully account for complex conjugation and the normalization of the Ramond periods. 

Let $\varpi$ be a relative closed holomorphic one-form on the supercurve.
We distinguish three normalizations in terms of a local Ramond coordinate $\theta$.
The raw normalization of \eqref{eq:period-maps} is:
\begin{equation} \label{eq:raw-odd-period}
    \left.\varpi\right|_{R_i}
= w_i^{\mathrm{raw}}(\varpi)\,d\theta.
\end{equation}
Witten's normalized Ramond residue is
\begin{equation}\label{eq:Witten-normalization}
w_i^{\mathrm{Wit}}(\varpi)
=\sqrt{2\pi i}\,w_i^{\mathrm{raw}}(\varpi).
\end{equation}
The normalization we will use 
treats the left- and right-chiral curves differently. It is:
\begin{equation}\label{eq:right-phase}
 w_L=w_L^{\rm raw},\qquad w_R=i\,w_R^{\rm raw}.
\end{equation}

We call a reduced pointed spin curve $(C,D_{NS},D_R,L)$
\emph{good} if $H^1(C,L)=0$. This defines an open
substack $\M^{\good}\subset\M$; its complement is
the \emph{bad locus}. 
Similarly, we write ${\matchcover}^{\good}$
for the open substack of the homology-matched
cover $\matchcover$ on which both curves are good.
On $\M^{\good}$, the relative closed holomorphic
one-forms form a locally free bundle $\mathscr Z=\pi_*Z^1_{\mathcal X/T}$
of rank $g|r$.
The ordinary period map
\[
p:\mathscr Z\longrightarrow\mathbb H
\]
assigns to a closed form its class in ordinary topological cohomology. The map \(w:\mathscr Z\to\Pi\mathcal E\) records its Ramond residues. The intersection pairing on \(\mathbb H\) and the residue pairing on \(\Pi\mathcal E\) are interpreted as graded-skew forms, with the usual Koszul sign convention.

With the sign of the square root fixed once and for all, Witten's family bilinear
identity \cite[eqs.~(2.12) and (4.2)]{Witten15} reads
\begin{equation}\label{eq:Witten-bilinear}
 \langle pz,pz'\rangle
 =q_{\EE}(w^{\rm Wit}z,w^{\rm Wit}z')
 =2\pi i\,q_{\EE}(w^{\rm raw}z,w^{\rm raw}z').
\end{equation}
On ${\matchcover}^{\good}$, use the
real homology matching $\kappa$ of \eqref{pairing}, and transport the complex orientation
of the conjugate curve to the common ordinary symplectic lattice.
Set $\sigma=(2\pi i)^{-1}\langle\ ,\ \rangle$ on that lattice.
Applying Witten's super Riemann bilinear identity \eqref{eq:Witten-bilinear} 
to the conjugate curve, and expressing both sides in the common homology convention of Section \ref{sec:neighborhood}, gives:
\begin{equation}\label{eq:left-right-bilinear-raw}
\begin{aligned}
 \sigma(p_Lz,p_Lz')
   &=q_L(w_L^{\rm raw}z,w_L^{\rm raw}z'),\\
 \sigma(p_Ru,p_Ru')
   &=-q_R(w_R^{\rm raw}u,w_R^{\rm raw}u'),
\end{aligned}
\end{equation}
where the minus sign is the sign of $\overline{2\pi i}$ in
this common homology convention. 
In terms of our preferred normalization \eqref{eq:right-phase},
both sides satisfy the \emph{same} bilinear identity
\begin{equation}\label{eq:bilinear-normalization}
 \sigma(p_az,p_az')=q_a(w_az,w_az'),
 \qquad a=L,R.
\end{equation}

Relative to the raw normalization \eqref{eq:raw-odd-period},
each right quotient $Q_i$ of rank $k_i$ acquires the factor $i$ on
its vectors. The determinant of the total quotient
$\widehat Q_{\kv}^{\,c}$ thus acquires the factor $i^{\sum_i k_i}=i^q$.

We fix the common scalar by requiring the balanced component
$q=s=5r$ to keep its raw normalization. The resulting comparison
weight is therefore
\begin{equation}\label{eq:phase-weight}
 \epsilon_q=i^{\,q-s}.
\end{equation}
These weights $\epsilon_q$ enter the definition of the completed measure 
in Section \ref{sec:spinors}. 
Their compatibility with the determinant-line identifications is proved 
in Lemma \ref{lem:phase-comparison}.
Choosing $-i$ in place of $i$, with the same balanced normalization,
multiplies the charge-$q$ coefficient by $(-1)^{q-s}$.
The two parity subsums are separately invariant
(Section~\ref{sec:ward-subsection}).

\subsection{The paired cone}
Recall that
\[
\sigma_L=\frac{1}{2\pi i}\langle\, ,\,\rangle_L.
\] 
After we have used $\kappa$ to identify $\HH_L$ and $\HH_R$ with $\HH$,
we have 
\[
J_0=\sigma^{-1}:\HH^{\vee}\to\HH.
\]
Equivalently, 
\[
J_\kappa
=\kappa_{\mathbb C}\circ\sigma_L^{-1}:
\mathbb H_L^\vee\longrightarrow\mathbb H_R.
\]
Using the left and right versions, $\alpha_L$ and $\alpha_R$, 
of the dual topological comparison map of \eqref{eq:alpha},
the inverse of the Hermitian form $h_V$ on $V$, and the
real homology matching $\kappa$ of \eqref{pairing}, define the intrinsic
pairing map:
\begin{equation}\label{eq:H}
 H:\Lambda_L\xrightarrow{\alpha_L}
   (\HH_L\otimes V)^{\vee}
 \xrightarrow{J_\kappa \otimes h_V^{-1}}
   \HH_R\otimes\overline V
 \xrightarrow{\alpha_R^{\vee}}\Lambda_R^{\vee},
\end{equation}
where $\Lambda_L=p_1^*\Lambda_{\jv}$ and
$\Lambda_R=p_2^*\Lambda_{\kv}^c$. Define the \emph{paired cone} by
\begin{equation}\label{eq:Cone}
 \mathscr C_{\jv,\kv}=\Fib(H)=\Cone(H)[-1].
\end{equation}
Our measure will be built from this complex.

\subsection{The good locus and the full period sequence}

\label{period bundle}
\label{sec:good-period-sequence}
Recall from Section~\ref{sec:normalization} that the good locus is
defined by the reduced condition
\begin{equation}\label{eq:good}
 H^1(C,L)=0,
\end{equation}
where $L$ is the generalized spin bundle of \eqref{eq:spin-data}.
Its pullback from both factors is ${\matchcover}^{\good}\subset{\matchcover}$.
For $r>0$, the complementary reduced
bad locus is characterized as the intersection of the loci where the normalized super
period matrix is singular, as the fermionic normalization varies
\cite[Section~2 and Theorem~2]{DO23}.
 The quotient parameters may still produce
cohomology jumps in the odd matter bundle $F_{L,\jv}$ over a
good curve.
For $r>0$, the good reduced locus is dense on each component
\cite[Sections~5.1 and~5.6]{Witten15}; see also \cite{DO23}. For $r=0$, it is dense on the even-spin
component, while the odd-spin component has empty good locus.

\paragraph{Why the space of closed forms is a bundle.}
Let $\OO'$ denote the subsheaf of $\OO_\X$ consisting of functions
whose restrictions to the Ramond divisors are independent of the odd
coordinate \emph{along those divisors}. Near
$R_i=\{z=0\}$ write $f=a(z)+\theta c(z)$. The requirement is
$c(0)=0$, so locally
\[
 f=a(z)+z\theta b(z),\qquad f|_{R_i}=a(0).
\]
The sheaf $\OO'$ is the structure sheaf of the Ramond
contraction, obtained in these coordinates by using $z\theta$ in
place of $\theta$.

On a split curve the even part of $\OO'$ is $\OO_C$, and its odd part is
$\Pi L(-D)$, where $D=D_R$ is the reduced Ramond divisor. Therefore,
\[
 H^0(C,\OO')=\C\oplus\Pi H^0(C,L(-D)).
\]
The generalized spin relation $L^2\simeq K_C(D)$ and Serre duality
give
\begin{equation}\label{eq:good-duality}
 H^0(C,L(-D))\simeq H^1(C,L)^\vee.
\end{equation}
Thus on a good split fiber the only global functions in $\OO'$ are
constants, whereas $H^1(C,\OO')$ has even dimension $g$ and odd
dimension $r$ (the latter follows from Riemann--Roch for $L(-D)$).

To establish the family statement over the full superbase, we
use cancellation of invertible blocks in locally free complexes.
Represent $R\pi_*\OO'$ locally by a finite two-term complex 
of free $\OO_T$-supermodules, as in the good-locus construction of
\cite[Section~5.1]{Witten15}. The canonical constant section gives
an invertible $1\times1$ even minor. Cancel it, exactly as in
Section~\ref{Removing constants}. At a good reduced point, there
are then no degree-zero fiber cohomology groups. Canceling the
remaining blocks that are invertible at that point leaves a complex
concentrated in degree one. This argument works over the full local
superring, so
\begin{equation} \label{locfree}
\pi_*\OO'=\OO_T,\qquad
 R^1\pi_*\OO'\ \text{is locally free of rank }g|r.
\end{equation}

The duality used for closed forms is described in
\cite[Section~5.1]{Witten15}. It is based on the extended relative Berezinian
$\Ber'(\X/T)$, consisting of relative Berezinian sections that are allowed
simple poles at the Ramond divisors, with residue independent of
the odd coordinate along each divisor. 

\noindent\begin{lemma} (relative comparison).
Put $R=\sum_i R_i$ and $\omega=\Ber(\X/T)$.
Restriction of relative one-forms to the superconformal distribution
$\mathscr D\subset T_{\X/T}$ induces an isomorphism of sheaves of
$\pi^{-1}\OO_T$-modules
\[
 \rho: Z^1_{\X/T}\xrightarrow{\ \sim\ }\omega'_{\X/T},
 \qquad \omega'_{\X/T}=\Ber'(\X/T).
\]
It identifies the ordinary and raw Ramond periods in
Section~\ref{sec:full-period-map} with those of
\cite[Section~3, equation~(14)]{DO24}.
\end{lemma}
\begin{proof}
The restriction map $\Omega^1_{\X/T}\to\mathscr D^\vee$ and the
superconformal identification $\mathscr D^\vee\simeq\omega(R)$
are intrinsic. Along $R$, the distribution is $T_{R/T}$, so that
$\mathscr D^\vee|_R=\Omega^1_{R/T}$. By definition
\cite[Section~3]{DO24}, $\omega'_{\X/T}$ is the inverse image
of $Z^1_{R/T}$ under restriction $\omega(R)\to\Omega^1_{R/T}$
on $R$. Hence $\rho$ sends closed relative forms into $\omega'_{\X/T}$.

To check that this restriction of $\rho$ is an isomorphism, take a
relative superconformal chart at a Ramond divisor. By the relative
holomorphic Poincar\'e lemma, a closed relative form has a local
primitive $F=a(z)+\theta b(z)$, whose coefficients are holomorphic
over the full base superalgebra. In the frame dual to
$D_\theta=\partial_\theta+z\theta\partial_z$, the coefficient of
$\rho(d_{\X/T}F)$ is
\[
 D_\theta F=b(z)+z\theta a'(z).
\]
A section of $\mathscr D^\vee$ belongs to $\omega'_{\X/T}$ precisely
when its coefficient has the form $b(z)+z\theta c(z)$, since its
restriction to $z=0$ must be independent of $\theta$.
Integrating $c$ locally in the relative coordinate $z$ gives a primitive
$a$ with $a'=c$, proving surjectivity. If $D_\theta F=0$, then
$b=0$ and $za'=0$. The relative coordinate $z$ is a non-zero-divisor
even over a nonreduced base, so $a'=0$ and $d_{\X/T}F=0$. This proves
injectivity. Away from $R$, the same argument uses
$D_\theta=\partial_\theta+\theta\partial_z$ and gives the usual
identification with $\omega$.

The Ramond restriction on both sides is $b(0)\,d\theta$.
Away from $R$ the inverse comparison sends $\rho(d_{\X/T}F)$ to
$d_{\X/T}F$, so integration along a cycle disjoint from $R$ gives
the same ordinary period. This recovers the coordinate comparison
of \cite[Appendix~C]{DO24} on each fiber. The construction uses
relative differentiation throughout and is natural under change of
superbase.
\end{proof}

Relative super Serre duality pairs the cohomology of this extended
Berezinian with that of $\OO'$ in complementary degrees. The
local-freeness proved in \eqref{locfree} therefore gives a bundle of global closed
forms. With the parity convention of Section~\ref{sec:sign-lines},
we obtain the good-locus period bundle
\begin{equation}\label{eq:good-period-bundle}
\scrZ=\pi_*Z^1_{\X/T}\simeq
\pi_*\operatorname{Ber}'(\X/T),\qquad
\rk\scrZ=g|r.
\end{equation}
For $g\geq2$ and $r>0$, local freeness and base change for the
cohomology of $\omega'_{\X/T}$ on the good locus are established in
\cite[Lemma~6.1]{DO24}, and the Lagrangian subbundle statement for its
period map is \cite[Proposition~6.2]{DO24}. The relative comparison
above identifies their period bundle with $\scrZ$.

Its full period map $\PP=(p,w)$ was defined in
\eqref{eq:period-maps} and modified in \eqref{eq:right-phase}. 
The ordinary period component has target
$\HH$ of rank $2g|0$, and the Ramond component records the odd
periods in $\Pi\EE$. On the right-hand curve the phase-adjusted
residue map is $w_R=i w_R^{\rm raw}$, as fixed in
\eqref{eq:right-phase}.

\paragraph{The Lagrangian period sequence.}
The family super Riemann bilinear identity
\eqref{eq:bilinear-normalization} says that the full period map
\begin{equation}\label{eq:lagrangian-period}
 \PP=(p,w):\scrZ\hookrightarrow\HH\oplus\Pi\EE
\end{equation}
has isotropic image for the graded-skew form
$\sigma\oplus(-q_{\EE})$. On a reduced good fiber the even part
of this map is the inclusion of $H^0(C,K_C)$ in $H^1(C,\C)$;
its odd part is the evaluation map
$H^0(C,L)\to\bigoplus_iL_{p_i}$, viewed after parity reversal.
The first is injective. The second is also injective, because its kernel
is $H^0(C,L(-D))=0$. Their maximal
nonzero minors remain invertible locally over the superbase.
Thus $\PP$ is a split inclusion of a subbundle  of rank $g|r$.

The ambient bundle has rank $2g|2r$ and a nondegenerate
bilinear form. Isotropy and the rank count show that the image is
its own orthogonal complement. Pairing an ambient vector with
the period/residue vector of an element of $\scrZ$ therefore
produces a surjection onto $\scrZ^\vee$, with this image as its
kernel. We obtain the exact sequence of locally free supermodules
\begin{equation}\label{eq:lagrangian-sequence}
 0\longrightarrow\scrZ
 \xrightarrow{\PP}\HH\oplus\Pi\EE
 \xrightarrow{\ (p^\vee\sigma,-w^\vee q_{\EE})\ }
 \scrZ^\vee\longrightarrow0.
\end{equation}
(Compare \cite[Proposition 6.2]{DO24}.)
The last map is the adjoint of $\PP$ for the displayed ambient
form. Its notation includes the graded transpose and Koszul signs
of Section~\ref{order}. The family bilinear identity 
\eqref{eq:bilinear-normalization} makes the composite
zero over the \emph{whole good superbase}; the split-inclusion and
rank argument then establish exactness there, including nilpotent
odd parameters.

We now specialize the canonical fiber construction of
Proposition~\ref{prop:global-period-fiber} to the good locus.
There, the constrained full period map $\PP_{\jv,V}$ of
\eqref{eq:constrained-full-period} replaces 
the derived constrained full period map $\PP^{\rm{der}}_{\jv,V}$: 
\begin{lemma}[Good period-fiber description]
\label{lem:period-model}
On the good locus the reduced-constant complex $B_{\jv}$ of
\eqref{eq:B-Lambda} admits a canonical presentation:
\begin{equation}\label{eq:period-model}
 B_{\jv}\simeq
 \left[\scrZ\otimes V
 \xrightarrow{\PP_{\jv,V}}
 (\HH\otimes V)\oplus\Pi\Qhat_{\jv}\right].
\end{equation}
The two terms are in cohomological degrees $0$ and $1$. 
This is compatible with the canonical map $(\HH\otimes V)[-1]\to B_{\jv}$ 
of \eqref{eq:top-map}. 
The map from ordinary topology is represented by
inclusion of $\HH\otimes V$ into degree one. 
\end{lemma}

\begin{proof}
Proposition~\ref{prop:global-period-fiber} identifies $B_{\jv}$
as the homotopy fiber
\[
\Fib\left(D_V\xrightarrow{\PP^{\mathrm{der}}_{\jv,V}}
T_V[1]\oplus\Pi\Qhat_{\jv}\right),
\]
with compatible maps from $T_V$. Here
\[T_V=T_{\C}\otimes V, \qquad
D_V=D_{\C}\otimes V, \qquad
T_{\C}:=\Cone(\OO_T\longrightarrow K_{\C}), \qquad
D_{\C}:=R\pi_*Z^1_{\X/T}.\]
We calculate this fiber over the good locus. 
Recall that
\[
H^1(T_V)=\HH\otimes V,\qquad
H^2(T_V)=V_T,
\]
while $H^0(T_V)=0$. Hence
\[
H^0(T_V[1])=\HH\otimes V,\qquad
H^1(T_V[1])=V_T.
\]

On the good locus, the results preceding
the lemma give
\[
H^0(D_V)=\scrZ\otimes V,
\]
where $\scrZ=\pi_*Z^1_{\X/T}$ is locally free
of rank $g|r$.

We claim that the other cohomology sheaf of
$D_V$ is canonically identified with $V_T$.
Indeed, apply $R\pi_*$ to the scalar
Poincar\'e sequence
\[
0\longrightarrow\underline\C_{\X/T}
\longrightarrow\OO_{\X}
\xrightarrow{d}Z^1_{\X/T}
\longrightarrow0,
\qquad
\underline\C_{\X/T}=\pi^{-1}\OO_T.
\]
The resulting long exact sequence contains
\[
\begin{aligned}
R^1\pi_*\underline\C_{\X/T}
&\longrightarrow R^1\pi_*\OO_{\X}
\longrightarrow R^1\pi_*Z^1_{\X/T}\\
&\xrightarrow{\delta}
R^2\pi_*\underline\C_{\X/T}
\longrightarrow R^2\pi_*\OO_{\X}=0.
\end{aligned}
\]
At a good split fiber the odd part of
$H^1(\OO_{\X})$ vanishes, since $H^1(C,L)=0$ at a good point.
On the even part, the map
\[
H^1(C,\C)\longrightarrow H^1(C,\OO_C)
\]
is surjective by the ordinary Hodge
decomposition.
This surjectivity persists locally over
the full superbase. Indeed, the degree-one
cohomology of a two-term locally free
representative of $R\pi_*\OO_{\X}$ commutes
with reduction to the closed fiber, since it is the
cokernel of the last differential; hence
super Nakayama applies to the cokernel.
Therefore the connecting morphism is
an isomorphism:
\begin{equation}\label{eq:trace-map}
\delta:R^1\pi_*Z^1_{\X/T}
\xrightarrow{\ \sim\ }
R^2\pi_*\underline\C_{\X/T}
\simeq\OO_T.
\end{equation}
Tensoring with $V$ gives the isomorphism
\begin{equation} \label{eq:Vtrace-map}
    \delta\otimes1_V:
H^1(D_V)
\xrightarrow{\ \sim\ }
H^2(T_V)\simeq V_T.
\end{equation}

To summarize, the cohomology
sheaves of the complexes in the derived full period map \eqref{eq:derived-constrained-full-period} are
\[
\begin{array}{c|cc}
&H^0&H^1\\ \hline
D_V&\scrZ\otimes V&R^1\pi_*Z^1_{\X/T}\otimes V\\
T_V[1]\oplus\Pi\Qhat_{\jv}&(\HH\otimes V)\oplus\Pi\Qhat_{\jv}&V_T
\end{array}.
\]
These identifications hold everywhere in moduli. Over the good locus, 
these sheaves are locally free and the degree-one connecting map \eqref{eq:Vtrace-map}
is an isomorphism.

For any complex \(C\) with cohomology concentrated in degrees 0 and 1, there is a canonical distinguished triangle
\[
H^0(C)\longrightarrow C
\longrightarrow H^1(C)[-1]\longrightarrow.
\]
Apply this to the source and target of \(\mathcal P^{\mathrm{der}}_{\mathbf j,V}\). We obtain a morphism of distinguished triangles
\[
\begin{array}{ccccc}
\mathscr Z\otimes V
&\longrightarrow&D_V
&\longrightarrow&V_T[-1]\\
\downarrow\mathcal P_{\mathbf j,V}
&&\downarrow\mathcal P^{\mathrm{der}}_{\mathbf j,V}
&&\downarrow\delta\otimes1_V\\
(\mathbb H\otimes V)\oplus\Pi\widehat Q_{\mathbf j}
&\longrightarrow&
T_V[1]\oplus\Pi\widehat Q_{\mathbf j}
&\longrightarrow&V_T[-1].
\end{array}
\]
Since the right-hand vertical arrow is an isomorphism \eqref{eq:Vtrace-map}, 
the natural map between the homotopy fibers of the other two vertical arrows is an equivalence.

Therefore,
\[
B_{\mathbf j}\simeq
\left[
\mathscr Z\otimes V
\xrightarrow{\mathcal P_{\mathbf j,V}}
(\mathbb H\otimes V)\oplus
\Pi\widehat Q_{\mathbf j}
\right],
\]
as claimed. The remaining assertions of the lemma are clear.

\end{proof}

\section{Regularity}

The paired cone $\mathscr C_{\jv,\kv}$ of
\eqref{eq:Cone} is the object from which we will obtain the
measure. Its main advantage is that ordinary periods account for all
its even cohomology: on ${\matchcover}$ the corresponding Hodge pairing is
nondegenerate. 
The key idea, following Deligne's regularity argument as
presented in \cite[Section~2.2]{FKP24}, is to represent
the shifted cone locally by a map between purely odd
bundles of equal rank. After reversing parity, this
becomes a map between ordinary vector bundles, whose
determinant defines a holomorphic section even where
the map becomes singular. This elementary observation is the source of our
regularity theorem.

\subsection{Two-term complexes} \label{Two-term complexes}

\begin{lemma}[Odd two-term determinant]\label{lem:det-section}
Let $A,B$ be (purely even) vector bundles,
and let $d_0:A\to B$ be a bundle map.
Consider the complex
\[
E\simeq[\Pi A\xrightarrow{d}\Pi B],
\]
in degrees $0,1$, where $d$ is obtained from $d_0$ by reversal of parity. 
The Berezinian line bundle is
\begin{equation}
\label{eq:odd-det-line}
\Ber E := \Ber \Pi A \otimes \Ber \Pi B ^{-1} = \det B \otimes \det A^{-1}.
\end{equation}
When $A,B$ are of the same rank $m$, $\Ber E$ has a canonical section
\[
\operatorname{can}(E) \in \Gamma (\Ber E)
\]
which can be identified with the ordinary determinant
\[
\det d_0 \in \Gamma (\det B \otimes \det A^{-1}).
\]
This canonical section is natural under quasi-isomorphisms and base change. 
\end{lemma}

\begin{proof}
The entries of the even differential $d: \Pi A\xrightarrow{d}\Pi B$ 
between the purely odd bundles $\Pi A, \Pi B$
belong to the commutative even subring. If $f^1d=d'f^0$, then
\[
\det d'=\det(f^1)\det(d)\det(f^0)^{-1},
\]
which is the transformation rule for \eqref{eq:odd-det-line}.
Adding or cancelling a contractible summand preserves this section.

To compare arbitrary presentations, first cancel those pairs of
free summands on which the differential is invertible. The residual
complex is minimal: its differential vanishes modulo the maximal
homogeneous ideal of the local superring. A quasi-isomorphism between
bounded complexes of free modules is a homotopy equivalence, and a
homotopy equivalence between minimal complexes is an isomorphism
modulo that ideal. Nakayama's lemma makes it a degreewise
isomorphism. We are thus reduced to the determinant transformation
rule above. The usual coherent determinant isomorphisms ensure that
these local sections glue, and the determinant polynomial commutes
with base change.
\end{proof}

\begin{remark} \label{reversal}
For $[\Pi\OO\xrightarrow{t}\Pi\OO]$, the section is $t$.
On the other hand, for $[\OO\xrightarrow{t}\OO]$, the acyclic section of the
determinant line bundle is $t^{-1}$. Parity reversal changes a possible pole
into a zero.

The Berezinian line bundle is even for every $m$, 
since its two factors each have parity $m\bmod2$. 
Interchanging the factors contributes the Koszul sign $(-1)^m$.

\end{remark}

\begin{remark} \label{even-odd}
More generally, for an acyclic two-term complex $E=[E^0\xrightarrow{D}E^1]$, 
the canonical section of $\operatorname{Ber}(E)$ 
is represented by $\operatorname{Ber}(D)^{-1}$. 
So when $E^0,E^1$ are purely even and $D=d_0$,
\[
\operatorname{can}(E) = \operatorname{Ber}(D)^{-1}= \operatorname{det}(D)^{-1}= \operatorname{det}(d_0)^{-1},
\]
while when $E^0,E^1$ are purely odd and $D=d=\Pi d_0$ (this is the case in the lemma),
\[
\operatorname{can}(E) = \operatorname{Ber}(D)^{-1}= \operatorname{Ber}(d_0) = \operatorname{det}(d_0).
\]
These identifications are compatible with cancellation of invertible blocks. 
In particular, if an invertible even block $A$ is canceled, 
and the remaining odd differential is $d_{\mathrm{eff}}$, 
the canonical section is represented in the original frames by 
$\det d_{\mathrm{eff}}/\det A$. We will return to this in Section \ref{sec:Comparison}.
\end{remark}

The preceding lemma assumes a two-term odd presentation. Next
we explain why a perfect complex acquires such a presentation when
its fiber cohomology has the required form.

\begin{lemma}[Local cancellation]\label{lem:minimal}
If the derived fiber of a perfect complex at a closed point has
cohomology only in degrees $0,1$, entirely odd and of equal
dimensions, then near that point the complex has the form
\eqref{eq:odd-normal-intro}.
\end{lemma}

\begin{proof}
Cancel every differential block invertible at the point. The
remaining free modules reduce to the cohomology of the derived
fiber. Thus only two purely odd modules of equal rank remain.
The remaining differential is an even matrix. (Its entries may of course
contain nilpotents, expressing the information about odd
deformations.) Since the cancellations are performed using invertible
blocks, they work throughout a neighborhood of the point.
\end{proof}

\subsection{Regularity}

To relate this argument to the construction of Sections~3 and~4,
recall from Proposition~\ref{prop:F} that on a split curve the odd
part of the constrained matter sheaf $\W_{\jv}$ is the parity
reversal of the odd matter bundle $F_{L,\jv}$, defined in
\eqref{eq:F-sequence}. Thus the fermionic summand of the
constrained matter complex $A_{\jv}=R\pi_*\W_{\jv}$ is
represented on that fiber by $\Pi R\Gamma(C,F_{L,\jv})$.
The analogous statement on the right involves the odd matter
bundle $F_{L',\kv}$ and the conjugate constrained matter complex
$A_{\kv}^c$. The paired cone $\mathscr C_{\jv,\kv}$ is formed
from these two constrained matter complexes by removing constant
functions and pairing the remaining parts through ordinary topology,
as explained in Section~4.

The condition on the ranks has a simple geometric meaning. By
\eqref{eq:F-Euler}, the Euler characteristics of the left and right
odd matter bundles $F_{L,\jv}$ and $F_{L',\kv}$ are $s-J(\jv)$
and $s-J(\kv)$, respectively. Their equality is exactly what makes
the surviving odd differential square.

\begin{theorem}[Regularity for equal-charge profiles]
\label{thm:regularity}
Suppose $J(\jv)=J(\kv)$. On
${\matchcover}_{\jv,\kv} := {\matchcover}\times G_{\jv}\times G_{\kv}^c$, the paired cone
$\mathscr C_{\jv,\kv}$ has locally the form
\eqref{eq:odd-normal-intro}. It therefore has a canonical holomorphic
section
\begin{equation}\label{eq:s-C}
s_{\jv,\kv} := \operatorname{can}(\mathscr C_{\jv,\kv})
\in\Gamma(\Ber\mathscr C_{\jv,\kv}).
\end{equation}
For balanced profiles, at points where
$H^0(C,F_{L,\jv})=H^1(C,F_{L,\jv})=0$
and the analogous conditions hold for the right odd matter bundle
$F_{L',\kv}$, this section agrees with the inverse determinant of
the ordinary derived period pairing. The section is holomorphic
throughout ${\matchcover}_{\jv,\kv}$, including at fermion-cohomology jumping loci.
\end{theorem}

\begin{proof}
Fix a closed bosonic point and abbreviate the left and right odd
matter bundles of \eqref{eq:F-sequence} by
$F=F_{L,\jv}$ and $F'=F_{L',\kv}$.

At the chosen closed point, put
\[
{U_L}=H^0(C_L,K_{C_L})\otimes V^\vee,
\qquad
{U_R}=H^0(C_R,K_{C_R})\otimes{\overline V^{\,\vee}}.
\]
Recall from \eqref{eq:Lambda-fiber} that
\[
\begin{aligned}
H^0(\Lambda_L)&={U_L}\oplus\Pi H^1(F)^\vee,\\
H^1(\Lambda_L)&=\Pi H^0(F)^\vee.
\end{aligned}
\]
Dualizing the analogous formulas on the right gives
\[
\begin{aligned}
H^{-1}(\Lambda_R^\vee)&=\Pi H^0(F'),\\
H^0(\Lambda_R^\vee)&={U_R}^\vee\oplus\Pi H^1(F').
\end{aligned}
\]

The defining triangle
\[
\mathscr C_{\jv,\kv}\longrightarrow\Lambda_L
\xrightarrow{H}\Lambda_R^\vee
\longrightarrow\mathscr C_{\jv,\kv}[1]
\]
therefore gives the exact sequence
\[
\begin{aligned}
0\longrightarrow&\ \Pi H^0(F')
\longrightarrow H^0(\mathscr C_{\jv,\kv})\\
\longrightarrow&\ {U_L}\oplus\Pi H^1(F)^\vee
\xrightarrow{H^0(H)}
{U_R}^\vee\oplus\Pi H^1(F')\\
\longrightarrow&\ H^1(\mathscr C_{\jv,\kv})
\longrightarrow\Pi H^0(F)^\vee
\longrightarrow0.
\end{aligned}
\]

By Proposition~\ref{prop:alpha}, the  period map $\alpha_{\jv}$
has zero odd part at a split point. Thus $H^0(H)$
vanishes on the odd summand, while its even part is
the ordinary Hodge pairing
\[
{U_L}\longrightarrow {U_R}^\vee.
\]
This pairing is an isomorphism by Hodge transversality on the full cover (Section~\ref{sec:neighborhood}). Therefore,
\[
\ker H^0(H)=\Pi H^1(F)^\vee,\qquad
\operatorname{coker}H^0(H)=\Pi H^1(F').
\]
The long exact sequence therefore reduces to

\begin{align}
0&\longrightarrow\Pi H^0(F')
\longrightarrow H^0(\mathscr C_{\jv,\kv})
\longrightarrow\Pi H^1(F)^{\vee}
\longrightarrow0,
\label{eq:C-cohom0}\\
0&\longrightarrow\Pi H^1(F')
\longrightarrow H^1(\mathscr C_{\jv,\kv})
\longrightarrow\Pi H^0(F)^{\vee}
\longrightarrow0.
\label{eq:C-cohom1}
\end{align}
These are the only cohomology groups of the fiber, and they are
purely odd. The difference between their dimensions is
\[
\chi(F')-\chi(F)=J(\jv)-J(\kv)=0.
\]
Local cancellation (Lemma~\ref{lem:minimal}) therefore produces two
purely odd bundles of equal rank. Lemma~\ref{lem:det-section}
constructs their intrinsic determinant section.

When the odd matter bundles $F=F_{L,\jv}$ and $F'=F_{L',\kv}$
are acyclic, the two reduced-constant dual complexes $\Lambda_L$
and $\Lambda_R$ are even bundles in degree zero, paired
nondegenerately by $H$.
Consistent with Remark \ref{even-odd},
the canonical section of their shifted cone is $\det(H)^{-1}$.
\end{proof}

\subsection{Restoring the constant determinant} \label{restore}

To compare the determinant section $s_{\jv,\kv}$ of the paired
cone $\mathscr C_{\jv,\kv}$ with the canonical line bundle of
supermoduli, we restore the determinant of the constant
$V$-valued functions removed in Section \ref{Removing constants}. These constants
contribute a copy of $\Delta_V=\det V$ on each chiral side.
The determinant functor gives
\begin{equation}\label{eq:constant-dets}
\Ber\Lambda_{\jv}=\Ber B_{\jv}
=\Ber A_{\jv}\otimes\Delta_V^{-1}
\end{equation}
and
\begin{equation}\label{eq:C-line}
\Ber\mathscr C_{\jv,\kv}
=(\Ber A_{\jv}\boxt\Ber A_{\kv}^c)
\otimes(\Delta_V\otimes\overline{\Delta_V})^{-1}.
\end{equation}

We denote by $\widetilde{s}_{\jv,\kv}$ the section obtained
from the paired-cone determinant $s_{\jv,\kv}$ by restoring
these constant determinant factors. The Hermitian form
$h_V$ introduced in Section \ref{sec:intro} provides the canonical
normalization needed for this identification: the inverse 
$\eta_h := (h_\Delta)^{-1} \in \Delta_V\otimes\overline{\Delta_V}$ 
of its determinant $h_\Delta$ is non zero, 
so tensoring the paired-cone section with $\eta_h$ gives
\begin{equation}\label{eq:h-A}
\widetilde{s}_{\jv,\kv}
:=s_{\jv,\kv}\otimes\eta_h
\in\Gamma(\Ber A_{\jv}\boxt\Ber A_{\kv}^c).
\end{equation}

\section{Mumford, target, and insertion line bundles} \label{Mumford}

We have seen that the paired cone $\mathscr C_{\jv,\kv}$  
gives a regular section of a determinant line bundle.
To turn it into a measure, we must relate this line bundle to the
Berezinian of moduli and the line bundle factors attached to the
punctures. There are two ingredients: the super Mumford isomorphism
handles the worldsheet geometry, while the Ramond quotient sequence
records the dependence on the five-dimensional target polarization.

\subsection{The canonical line bundle and NS factors}

The super Mumford isomorphism for punctured super Riemann surfaces
(see \cite{V88, RSV89, Di19} and Theorem B of \cite{FKP20}) says:
\begin{equation}\label{eq:SM}
K_{\M} :=\Ber\Omega_{\M} \simeq\lambda^5\otimes\PP_{\mathrm{NS}}.
\end{equation}
Here:
\begin{itemize}
\item $\omega := \omega_{\X}$ is the odd relative dualizing line bundle; 
\item $\lambda=\Ber R\pi_*\OO_{\X}$, identified with
$\Ber R\pi_*\omega$ by super Serre duality; 
\item $s_a$ are the sections corresponding to the NS punctures; 
\item $P=\sum_aP_a$ is the associated divisor, as in Section \ref{Punctured supercurves};
\item $\PP_{\mathrm{NS}}=\bigotimes_a\LL_a,$ where
the odd line bundle factors (rank $=0|1$)  attached to the NS punctures are:
\begin{equation}\label{eq:NS-lines}
\LL_a= s_a^*\omega \simeq {\Ber}({\pi_a}_*\bigl(\omega^3(P)|_{P_a})\bigr).
\end{equation}
Here we write $\pi_a=\pi|_{P_a}$, 
and the natural identification in the last equation is given in \cite[Lemma~8.7]{FKP20}.
In fact, by \cite[Lemma~8.7]{FKP20}, for any odd line bundle $M$ on $\mathcal X$, there is a natural isomorphism
\[
\operatorname{Ber}({\pi_a}_*\bigl(M|_{P_a})\bigr)
\simeq\mathcal L_a.
\]
In the derivation of the super Mumford formula, this identification is applied to the restriction of $\omega^3(P+2R)$, equivalently \(\omega^3(P)\), to \(P_a\); see \cite[Lemma~8.11]{FKP20}.
\end{itemize}
The super Mumford isomorphism \eqref{eq:SM} holds for arbitrary numbers of NS and Ramond punctures.
For the derivation with both kinds of punctures, see also
\cite[Appendix~B, equations~(20)--(23)]{DO24}. 
The NS punctures contribute the above line bundles $\mathcal L_a$, 
while the Ramond puncture contributions cancel through the canonical trivializations 
of the squares of their associated sign line bundles; see \cite[Lemma~8.11 and Theorem B]{FKP20}.
Ramond dependence is accounted for by the
Ramond line bundle and coefficient constructions below.

\subsection{The full coefficient line bundle}

We next follow the target-dependent factors through the same
construction. Recall that the defining sequence
\eqref{eq:W-sequence} for the constrained matter sheaf
$\W_{\jv}$ has quotient
\[
\bigoplus_i i_{i*}
\bigl(Z^1_{R_i/T}\otimes Q_i\bigr).
\]
Its derived pushforward is the purely odd bundle
\[
\Q_{\jv}
=\Pi\Qhat_{\jv}
=\bigoplus_i\Pi(\ell_i\otimes Q_i)
\]
introduced in \eqref{eq:Qhat}. The pushforward is
concentrated in degree zero because the Ramond divisors
are affine over the base. This is the quotient term in
the exact triangle \eqref{eq:matter-triangle}.
Its inverse Berezinian gives
the graded line bundle:
\begin{equation}\label{eq:R-factor}
\scrR_{\jv}=(\Ber\Q_{\jv})^{-1}
=\Pi^{J(\jv)}
\bigotimes_i(\ell_i^{j_i}\otimes\det Q_i).
\end{equation}
Here $\Pi^{J(\jv)}$ records the parity of the determinant of the
odd quotient; $\ell_i^{j_i}$ records its Ramond orientation
character, and $\det Q_i$ records the chosen target quotient.
Keeping these three factors together will make the later spinor
interpretation transparent.

\begin{proposition}\label{prop:line-bookkeeping}
For every (not necessarily balanced) profile $\jv$, 
\begin{align}
\Ber A_{\jv}
&\simeq\lambda^5\otimes
\Delta_V^{\,1-g-r}\otimes\scrR_{\jv},
\label{eq:A-line}\\
K_{\M}\otimes(\Ber A_{\jv})^{-1}
&\simeq\PP_{\mathrm{NS}}\otimes
\Delta_V^{\,g+r-1}\otimes\scrR_{\jv}^{-1}.
\label{eq:generalized-Mumford}
\end{align}
\end{proposition}

\begin{proof}
The exact triangle \eqref{eq:matter-triangle} expresses the
constrained matter complex $A_{\jv}$ as the unconstrained
structure-sheaf complex with its Ramond quotient removed. 
This gives
\[
\Ber A_{\jv} \simeq \Ber(R\pi_*\OO_\X\otimes V)\otimes\scrR_{\jv}.
\]
For a perfect supercomplex $E$ and an
even rank-$m$ vector space $V$,
\[
\Ber(E\otimes V)=(\Ber E)^m\otimes
(\det V)^{\chi_{\mathrm s}(E)}.
\]
We apply this tensor-product formula to $R\pi_*\OO_\X\otimes V$.
Here
\[
\chi_{\mathrm s}(R\pi_*\OO_{\X})
=\chi(\OO_C)-\chi(L)=1-g-r,
\]
giving \eqref{eq:A-line}.
Combining that identity with the Mumford isomorphism
\eqref{eq:SM} gives \eqref{eq:generalized-Mumford}.
\end{proof}

\begin{remark}{Normalization of the ordered coefficient lines.} \label{normalization}
For the coefficient construction of Section \ref{sec:spinors}, we define
the composite determinant line bundle identification leading to
(6.6) by the following procedure. This fixes the relative
normalization across all profiles, including the signs
arising from the shifted duality in (5.5).
Put
\[
 P=\widehat Q_{\mathbf j},\qquad
 Q=\widehat Q_{\mathbf k}^{c},\qquad
 \mathcal L_0=\operatorname{Ber}{\mathscr C}_{\mathbf0,\mathbf0}.
\]
The quotient triangles defining the reduced-constant complexes
induce distinguished triangles
\[
 {\mathscr C}_{\mathbf0,\mathbf k}
 \longrightarrow{\mathscr C}_{\mathbf j,\mathbf k}
 \longrightarrow(\Pi P)^\vee\longrightarrow
\]
and
\[
 \Pi Q[-1]\longrightarrow
 {\mathscr C}_{\mathbf0,\mathbf k}
 \longrightarrow{\mathscr C}_{\mathbf0,\mathbf0}
 \longrightarrow.
\]
We use the resulting graded determinant isomorphism
\[
 \operatorname{Ber}{\mathscr C}_{\mathbf j,\mathbf k}
 \simeq
 \operatorname{Ber}(\Pi Q[-1])
 \otimes\mathcal L_0
 \otimes\operatorname{Ber}((\Pi P)^\vee).
\]

The quotient factors are identified with
${\scrR}_{\mathbf j}$ and ${\scrR}_{\mathbf k}^{c}$
by ordinary ordered determinant evaluation.
More precisely, for an ordered frame $p_1,\ldots,p_q$
of $P$ and its ordinary dual frame $p^1,\ldots,p^q$,
the left identification sends
\[
 (p^1\wedge\cdots\wedge p^q)^{-1}
 \longmapsto p_1\wedge\cdots\wedge p_q.
\]
On the right, the inverse of the Berezinian frame of
$\Pi Q$ corresponds to the ordinary determinant frame
of $Q$. The puncturewise decomposition of each ordinary
determinant uses the prescribed puncture order.

We then apply the graded symmetry to place the factors
in the order
\[
 \mathcal L_0\otimes{\scrR}_{\mathbf j}
               \otimes{\scrR}_{\mathbf k}^{c}.
\]
The scalar-line identification is the zero-profile
instance of (5.6) and (6.4), followed by the constant
and target determinant normalizations.
This specifies the relative normalization of the
coefficient lines for all profiles.
\end{remark}

Combining the normalized determinant section
$\widetilde{s}_{\jv,\kv}$ of \eqref{eq:h-A}
with the determinant line bundle identifications
\eqref{eq:generalized-Mumford}, we obtain a
holomorphic section of the following line
bundle on ${\matchcover}\times G_{\jv}\times G_{\kv}^c$:
\begin{equation}\label{eq:pre-spin-coeff}
\begin{split}
&(K_{\M}\boxt K_{\M^c})\otimes
(\PP_{\mathrm{NS}}^{-1}\boxt(\PP_{\mathrm{NS}}^c)^{-1})\\
&\hspace{8mm}\otimes
\Delta_V^{\,1-g-r}\overline{\Delta_V}^{\,1-g-r}
\otimes(\scrR_{\jv}\boxt\scrR_{\kv}^c).
\end{split}
\end{equation}

\section{Spinor coefficients and equal-charge sectors}
\label{sec:spinors}

The section constructed in Section~6 depends on auxiliary quotients
$V\twoheadrightarrow Q_i$ at the Ramond punctures. Our next task is
to collect this dependence into a tensor on ${\matchcover}$, the
homology-matching cover of Section~\ref{sec:neighborhood}.
The key observation is that a section of the determinant line bundle of the
universal quotient is an exterior tensor in $V$. As the quotient
ranks vary, the exterior powers fit together into a spacetime spinor
representation. Thus the Grassmannians provide a way to construct
spinor coefficients from the determinant of the paired cone
$\mathscr C_{\jv,\kv}$.

There are two steps. We first identify the coefficient bundles and
assemble a holomorphic tensor. Section~\ref{sec:invariance}
will then prove that its normalized equal-charge sum is invariant
under the full spacetime spin group.

\subsection{The half-determinant and Ramond spinors} \label{spin}

Recall that $V$ has dimension five and $\Delta_V=\det V$.
The quadratic space $V\oplus V^\vee$ has the evaluation pairing
between its two summands. Its spin representation can be realized
on the exterior algebra of $V$. In this realization, the action of
$\GL(V)$ on $\bigwedge^\bullet V$ must be multiplied by the inverse
square root of its determinant. This is the \emph{half-determinant
character}; it is what converts the exterior-algebra action into
the spin action.

More explicitly, use the double cover
\[
 \widetilde{\GL}(V)=\{(g,z):g\in\GL(V),\ z^2=\det g\}
\]
and let $\delta_V$ be its one-dimensional representation on which
$(g,z)$ acts by $z$. Thus $\delta_V^{\otimes2}=\Delta_V$.
The metric $h_V$ of Section~1 induces a metric on $\Delta_V$ and
its positive square root on $\delta_V$.

At the $i$th Ramond puncture, the sign line bundle $\ell_i$ and its
quadratic trivialization were defined in Section~\ref{sec:sign-lines}.
For $0\leq j\leq5$, put
\begin{equation}\label{eq:spin-slots}
\scrS_{i,j}
=\Pi^j\bigl(
\ell_i^j\otimes\delta_V^{-1}
\otimes\textstyle\bigwedge^jV
\bigr),
\qquad
\scrS_i=\bigoplus_{j=0}^5\scrS_{i,j}.
\end{equation}
Here $j$ is the exterior degree, whereas $j_i$ denotes the degree
specified at this puncture by a quotient profile. The factor
$\ell_i^j$ records the change of sign under reversal of its Ramond
frame, and $\Pi^j$ gives the exterior-degree parity. Since
$\ell_i^2\simeq\OO$, the sum has the following ungraded description:
\[
\scrS_i\simeq(S^+\otimes\OO)\oplus(S^-\otimes\ell_i),
\qquad
S^\pm=\delta_V^{-1}\bigwedge^{\mathrm{even/odd}}V.
\]
The two summands are the two chiral spin representations \cite{FH91}.
For a quotient $V\to V/V_i$ of rank $j_i$, its dual determinant
spans the exterior line $\det(V_i^\perp)\subset\bigwedge^{j_i}V^\vee$,
where $V_i^\perp$ is the annihilator of $V_i$. In the dual exterior
model it is killed by contraction with $V_i$ and by exterior multiplication
by $V_i^\perp$. Thus $V_i\oplus V_i^\perp$ is its maximal isotropic
annihilator. This is the pure-spinor line of the external state paired
with the rank-$j_i$ coefficient; the fixed half-determinant and sign
lines give its transformation law \cite[Appendix~C]{Witten13}.

The Clifford action can be described explicitly on
$\bigwedge^\bullet V$. For $v\in V$, let
$\varepsilon_v$ denote exterior multiplication by $v$,
and for $\alpha\in V^\vee$, let $\iota_\alpha$
denote contraction by $\alpha$. These operators satisfy
\[
\iota_\alpha\varepsilon_v+
\varepsilon_v\iota_\alpha=\alpha(v)\,\mathrm{id}.
\]

Products of two such operators have no remaining
sign-line twist. They give the action of the even Clifford algebra
of $V\oplus V^\vee$, and hence of its spin group, on $\scrS_i$.
The target space has dimension ten; the Ramond sign line bundle supplies
the additional worldsheet transformation law of each coefficient.

The Hermitian form $h_V$ selects the compact real form
$G=\Spin(10)$ of $\Spin(V\oplus V^\vee)$. The action on a tensor
product of puncture factors is diagonal: the same spacetime
transformation acts at every puncture. On the right factors we use
the conjugate representation of this compact group. Its Lie algebra
action is extended complex-linearly when needed. The metric gives
the linear identification $\overline V\simeq V^\vee$ used in the
left--right pairing of \eqref{eq:H}.
This is the Euclidean real form; its two half-spin representations
are complex conjugates. The Ward identity complexifies to
$\mathfrak{so}(10,\C)$. For the Lorentzian real form $\Spin(9,1)$,
each half-spin representation has its own Majorana--Weyl real
structure. We use the Euclidean conjugate-right convention throughout.

To relate these spinor bundles to the quotient determinants, recall
the universal rank-$j$ quotient $Q_i$ on $\Gr_{5-j}(V)$ and define
\[
\scrT_{i,j}
=\Pi^j(\ell_i^j\otimes\delta_V^{-1}\otimes\det Q_i).
\]
This is a line bundle over the product of the worldsheet base and that
Grassmannian. The Ramond coefficient line $\scrR_{\jv}$ from
\eqref{eq:R-factor} then satisfies
\begin{equation}\label{eq:R-to-T}
\scrR_{\jv}
=\Delta_V^r\otimes\bigotimes_i\scrT_{i,j_i}.
\end{equation}
Indeed, the $2r$ half-determinant factors in the product on the
right contribute $\delta_V^{-2r}=\Delta_V^{-r}$. Substitution
into \eqref{eq:pre-spin-coeff} leaves the fixed line
$\Delta_V^{1-g}\otimes\overline{\Delta_V}^{1-g}$, independently
of the profile. The tensor $\eta_h$ of Section \ref{restore} trivializes
$\Delta_V\otimes\overline{\Delta_V}$; its $(1-g)$th tensor power
trivializes this remaining line. We therefore obtain coefficients
in the puncture line bundles $\scrT_{i,j_i}$ and their right conjugates.

\subsection{Multilinear assembly}

\begin{lemma}[Pl\"ucker sections / {Borel--Weil--Bott}]\label{lem:plucker}
For the universal rank-$j$ quotient $Q$ on $\Gr_{5-j}(V)$,
\[
H^0(\Gr_{5-j}(V),\det Q)=\bigwedge^jV,
\]
and the higher cohomologies vanish.
\end{lemma}

\begin{proof}
This is the {Borel--Weil--Bott} theorem for the Grassmannian of rank-\(j\) quotients, 
applied to the partition $(1^j)$; see e.g. \cite{Wey03}, §4.1. 
\end{proof}

We apply the lemma to every puncture, on both sides. All canonical
and NS line bundle factors below are pulled back to ${\matchcover}$ from the
appropriate worldsheet factor; the notation $\boxt$ records this
left--right distinction.

\begin{proposition}\label{prop:spinor-sectors}
For every equal-charge pair, the determinant construction gives a section
\begin{equation}\label{eq:mu-tensor}
\bmu_{\jv,\kv}\in\Gamma\bigl({\matchcover},
(K_{\M}\boxt K_{\M^c})\otimes
(\PP_{\mathrm{NS}}^{-1}\boxt(\PP_{\mathrm{NS}}^c)^{-1})
\otimes\bigotimes_i\scrS_{i,j_i}
\otimes\bigotimes_i\scrS^c_{i,k_i}\bigr).
\end{equation}
It is holomorphic throughout ${\matchcover}$, including at
fermion-cohomology jumping loci, and is natural under worldsheet
isomorphisms and target isometries preserving $V$.
\end{proposition}

\begin{proof}
Theorem~\ref{thm:regularity} gives the section of the paired-cone
line bundle $\Ber\mathscr C_{\jv,\kv}$ over
${\matchcover}\times G_{\jv}\times G_{\kv}^c$. The entire product of quotient Grassmannians is available over every
point of the matching cover.

Restore constants using $\widetilde s_{\jv,\kv}$ in
\eqref{eq:h-A}, apply the line bundle identifications in Section \ref{Mumford}, and
then use \eqref{eq:R-to-T}. The resulting Grassmannian dependence
is a section of the product of the $\det Q_i$ lines and their
right conjugates.

Applying Lemma~\ref{lem:plucker} to each Grassmannian
factor identifies this family of determinant sections
with a unique spinor-valued tensor
$\bmu_{\jv,\kv}$ in the bundle \eqref{eq:mu-tensor}.
The dependence on the superbase is clearly holomorphic. The
naturality of the quotient, determinant, and sign line bundle constructions
proves naturality of the section.
\end{proof}

The degree decompositions in \eqref{eq:spin-slots} embed the bundles
for individual profiles into the full product of spinor bundles.
We use these embeddings when summing their sections.  
For each integer
$0\leq q\leq10r$, collect the profiles of total charge $q$ on
both sides. With $s=5r$ and the weight
$\epsilon_q=i^{q-s}$ from \eqref{eq:phase-weight}, set
\begin{equation}\label{eq:mu-q}
 \bmu_q=\sum_{J(\jv)=J(\kv)=q}\bmu_{\jv,\kv},
 \qquad
\displaystyle
 \muhat=\sum_{q=0}^{10r}\epsilon_q\bmu_q
       =\sum_{q=0}^{10r}i^{\,q-s}\bmu_q.
\end{equation}
This is the spinor-valued measure announced in
Theorem~\ref{thm:main}. Lemma~\ref{lem:phase-comparison}
will identify the phase in this comparison, while the ordering of
Section \ref{order}
(left before right, even before odd, subobject before quotient)
fixes the relative exterior signs. The balanced projection
is $\bmu_s$, whose weight is $i^0=+1$. For $r=0$ the only profile is
empty and the sum is the scalar coefficient $\bmu_0$.

For later use, define the dual coefficient bundle
\begin{equation}\label{eq:external-bundle}
\mathscr E_{\ext}
=
(\PP_{\mathrm{NS}}\boxt\PP_{\mathrm{NS}}^c)
\otimes
\bigotimes_{i=1}^{2r}\scrS_i^\vee
\otimes
\bigotimes_{i=1}^{2r}(\scrS_i^c)^\vee.
\end{equation}
At a mixed label this formula gives one Ramond spinor factor and the
opposite NS insertion factor. For example, at an R--NS label the factor
of $\mathscr E_{\ext}$ is $\scrS_{L,i}^\vee\otimes\mathcal L^c_{R,i}$.
The indices in each Ramond product enumerate that side's Ramond labels.
All factors are pulled back to $\matchcover$ from the corresponding
moduli space.
Thus the completed tensor $\muhat$ is a section of
$(K_{\M}\boxt K_{\M^c})\otimes\mathscr E_{\ext}^\vee$.

\begin{remark}[States and dual states]\label{rem:dual-states}
Evaluation pairs a coefficient in $\scrS_i$ with a section of
$\scrS_i^\vee$. The spin-invariant charge-conjugation pairing
pairs complementary exterior degrees, and takes values in $\ell_i$: 
the degrees sum to five, the two factors $\delta_V^{-1}$ cancel $\det V$, 
and $\ell_i^5\simeq\ell_i$. Thus, as ungraded spin representation
bundles,
\[
 \scrS_i^\vee\simeq\ell_i\otimes\scrS_i,
\]
with the two chiralities interchanged. 
\end{remark}

\section{Invariance}
\label{sec:invariance}

Our goal in this section is to prove $\mathfrak{so}(10)$-invariance
of our measure.

\subsection{Matching ordinary periods}

Work on ${\matchcover}^{\good}$, as defined in
Section~\ref{sec:normalization}. Use the matching $\kappa$ to
identify the two ordinary cohomology bundles $\HH_L,\HH_R$ with a single bundle
$\HH$. The period bundles $\scrZ_L,\scrZ_R$ and their maps
$p_L,p_R$ are the pullbacks of \eqref{eq:period-maps}. We define:
\begin{equation}\label{eq:matching-map}
M:\scrZ_L\oplus\scrZ_R\longrightarrow\HH,
\qquad M(z_L,z_R)=p_L(z_L)-p_R(z_R).
\end{equation}
At a reduced point, each ordinary Hodge subspace is Lagrangian
in $\HH$. Nondegeneracy of their mutual pairing means that their
intersection is zero: a vector in the intersection would be
orthogonal to both subspaces. Their dimensions add to $2g$, so
together they span $\HH$. 
Therefore the even block of $M$ is invertible on the reduction,
and hence over a neighborhood in the full superbase.

Write $\mathscr N=\ker M$. It is a locally free bundle on ${\matchcover}^{\good}$.
Its rank is $0|2r$, since the source and target of $M$ have ranks $2g|2r$ and $2g|0$.
Its elements are pairs of forms with matching periods. Restrict
$(w_L,w_R)$ to $\mathscr N$ and reverse parity in both source
and target. Let $K$ denote the image. 

\begin{proposition}[Combined residue subbundle]\label{prop:K}
This construction gives a rank-$2r$ subbundle on ${\matchcover}^{\good}$:
\begin{equation}\label{eq:K}
K\subset\EE_L\oplus\EE_R
\end{equation}
which is maximal isotropic for the difference form $q_L\oplus(-q_R)$.
\end{proposition}

A similar result was proved in \cite[Lemma 2.2 and Thm. 3.3]{DO24}.

\begin{proof}
At a reduced good pair, non-degeneracy of $M$ makes the even components
of a period-matched pair zero. The remaining components belong to
$\Pi H^0(C_L,L)$ and $\Pi H^0(C_R,L')$. Their residue maps are
injective: the kernel on either side is $H^0(L(-D))$, which
vanishes by \eqref{eq:good-duality}. Thus the combined residue
map on $\mathscr N$ has a full-rank minor at the reduced point.
That minor is a unit nearby, giving a subbundle embedding and an
identification $\mathscr N\simeq\Pi K$.

For two pairs $(z_L,z_R)$ and $(z_L',z_R')$ in $\mathscr N$,
the bilinear identities give
\eqref{eq:bilinear-normalization}:
\[
\begin{split}
&q_L(w_Lz_L,w_Lz_L')-q_R(w_Rz_R,w_Rz_R')\\
&\qquad=\sigma(p_Lz_L,p_Lz_L')
       -\sigma(p_Rz_R,p_Rz_R')=0,
\end{split}
\]
where the last equality uses the two matching conditions. After parity
reversal this becomes the claimed isotropy for the symmetric difference form on
$\EE_L\oplus\EE_R$. The image has half the ambient rank, and
is a subbundle, so it equals its orthogonal complement.
\end{proof}

\subsection{The common exterior tensor and its components.} \label{common}\label{sec:combined}
\paragraph{The common exterior tensor.}
Let $W=\overline V\simeq V^\vee$, 
where the identification uses the hermitian $h_V$. Put
$X_L=\mathcal E_L\otimes W$ and
$X_R=\mathcal E_R\otimes W$.
The maximal isotropic bundle
$K\subset\mathcal E_L\oplus\mathcal E_R$
has rank $2r$.
Tensoring with $W$ we get an inclusion
\begin{equation} \label{f}
   f : K \otimes W \hookrightarrow (\EE_L\oplus\EE_R) \otimes W = X_L \oplus X_R,
\end{equation}
where the bundles have ranks $10r, 20r$ respectively.
We interpret this map as a tensor
\begin{equation}
    f \in (K \otimes W)^{\vee} \otimes ((\EE_L\oplus\EE_R) \otimes W),
\end{equation}
and denote its $10r$-th exterior power:
\begin{equation}
    F \in \det(K \otimes W)^{\vee} \otimes \bigwedge^{10r}((\EE_L\oplus\EE_R) \otimes W).
\end{equation}

\paragraph{The components.}
We fix a pair of profiles $\jv, \kv$, and work on the product
${\matchcover}^{\good}_{\jv, \kv}$ of
${\matchcover}^{\good}$ with the relevant Grassmannians.
Let $\phi: {\matchcover}^{\good}_{\jv, \kv} \to {\matchcover}^{\good}$
denote the projection, whose fibers are products of Grassmannians. 
We pull everything back to 
${\matchcover}^{\good}_{\jv, \kv}$, omitting the $\phi^*$
to keep the notation manageable.
On the left, the quotient map $P_{\jv}$
from \eqref{eq:Qhat} has dual
$\Qhat_{\jv}^{\vee}\to\EE_L^{\vee}\otimes V^\vee$.
Compose it with the inverse of the quadratic identification
$q_L:\EE_L\to\EE_L^\vee$ to obtain
\[
 i_{\jv}:\Qhat_{\jv}^{\vee}\hookrightarrow X_L,
\]
and therefore a quotient  $X_L/i_{\jv}(\Qhat_{\jv}^{\vee})$.
To specify the right-hand quotient map, recall that
$\EE$ and $\Qhat_{\kv}$ are universal bundles on
the original moduli space and its Grassmannian
extension. Their conjugates, on the conjugate
moduli space, fit in the quotient map
\[
P_{\kv}^{c}:
\EE^{c}\otimes\overline V
\longrightarrow\Qhat_{\kv}^{c}.
\]
The right-hand residue bundle $\EE_R$ is the
pullback of $\EE^{c}$ from the conjugate moduli
space; equivalently, it is the direct sum of
the Ramond sign line bundles on the right-chiral
curve. Thus, with $W=\overline V$, the conjugate
quotient map gives
\[
P_{\kv,R}:
\EE_R\otimes W\longrightarrow\Qhat_{\kv}^{c}.
\]
We therefore define
\begin{equation}
    t_{\jv,\kv} := (X_L/i_{\jv}(\Qhat_{\jv}^{\vee}))
\oplus \widehat Q_{\mathbf k}^{\,c}.
\end{equation}
This $t_{\jv,\kv}$ is a bundle, of rank $10r - J(\jv) + J(\kv)$,
over ${\matchcover}^{\good}_{\jv, \kv}$.
Its determinant is
\begin{equation}\label{Tjk}
\begin{aligned}
 T_{\jv,\kv}:=\det t_{\jv,\kv}
 &=\det X_L\otimes\det\Qhat_{\jv}\otimes\det\Qhat_{\kv}^{\,c}\\
 &=\det X_L\otimes
 \bigotimes_{i=1}^{2r}\bigl(\ell_{L,i}^{j_i}\otimes\det Q_{L,i}\bigr)
 \otimes
 \bigotimes_{i=1}^{2r}\bigl(\ell_{R,i}^{k_i}\otimes\det Q_{R,i}\bigr).
\end{aligned}
\end{equation}
Here $Q_{L,i}$ and $Q_{R,i}$ are the ordinary tautological quotients
on the left and conjugate right Grassmannians, of ranks $j_i$ and $k_i$,
respectively.

By the {Borel--Weil} result from Lemma \ref{lem:plucker}, we have
\begin{equation} \label{pi_T}
    \phi_*(T_{\jv,\kv}) = \det X_L \otimes 
    \left((\otimes_{i=1}^{2r} \ell_{L,i}^{j_i}) \otimes (\otimes_{i=1}^{2r} \ell_{R,i}^{k_i}) \right)
    \otimes
    (\otimes_{i=1}^{2r} \wedge^{j_i}W^{\vee})
    \otimes (\otimes_{i=1}^{2r} \wedge^{k_i}W).
\end{equation}
The vanishing of higher cohomology (=Bott's part of the {Borel--Weil--Bott} theorem) 
makes equation \eqref{pi_T} compatible with base change.

Here and below, we make free use of standard identities such as
\[
\det(A \otimes B) = (\det A)^{\dim B} \otimes  (\det B)^{\dim A},
\]

\[
\wedge^c (A \oplus B) = \bigoplus_{a+b=c} \wedge^a A \ \otimes \ \wedge^b B,
\]
and
\[
\wedge^a A = \det A \otimes \wedge^{\dim A -a} A^{\vee}.
\]

By composing the projection $X_L\oplus X_R\longrightarrow t_{\jv,\kv}$
with the map $f$ of \eqref{f}, we obtain the residue map in sector $\jv,\kv$:
\begin{equation} \label{fjk}
    f_{\mathbf j,\mathbf k}:
K\otimes W\longrightarrow
t_{\mathbf j,\mathbf k}.
\end{equation}

When the profiles $\jv, \kv$ have equal charge, both $K\otimes W$ and 
$t_{\mathbf j,\mathbf k}$ have the same rank $10r$. We therefore define
\begin{equation} \label{Fjk}
F_{\mathbf j,\mathbf k} := \det(f_{\mathbf j,\mathbf k}) \in 
\det(K \otimes W)^{\vee} \otimes T_{\mathbf j,\mathbf k}
\simeq(\det\EE_L)^5\otimes(\det K)^{-5}
\otimes\det\Qhat_{\jv}\otimes\det\Qhat_{\kv}^{c},
\end{equation}
where we have plugged special cases of the first standard identity:
$\det(K\otimes W)\simeq(\det K)^5\otimes(\det W)^{2r}$,
$\det X_L \simeq (\det\EE_L)^5\otimes(\det W)^{2r}$,
into equation \eqref{Tjk}.

\paragraph{The decomposition.}
Combining the definition \eqref{eq:residue-bundle}:
\[
\EE_L=\bigoplus_{i=1}^{2r}\ell_{L,i}, \qquad \EE_R=\bigoplus_{i=1}^{2r}\ell_{R,i},
\]
the self-duality of each of $\ell_{L,i}, \ell_{R,i}$
(which follows from the non-degeneracy of the pairings $q_L,q_R$),
and the standard identities above,
we decompose $F$ into complementary-charge sectors $\jv',\kv$ with $J(\jv') + J(\kv) = 10r$, 
and then into equal-charge sectors $\jv, \kv$ with $j_i := 5-j'_i$, so  $J(\jv)=J(\kv)$:
\begin{align}
        F \in \det(K \otimes W)^{\vee} \ & \otimes \bigwedge^{10r}((\EE_L\oplus\EE_R) \otimes W) \\
    = \det(K \otimes W)^{\vee} \ & \otimes
    \left[ \bigoplus_{\substack{\jv',\kv\\J(\jv')+J(\kv)=10r}} \otimes_{i=1}^{2r} \wedge^{\jv'(i)}(\ell_{L,i}\otimes W)
    \otimes \otimes_{i=1}^{2r} \wedge^{\kv(i)}(\ell_{R,i}\otimes W)\right]  \notag \\
    = \det(K \otimes W)^{\vee} \ & \otimes
    \left[\bigoplus_{\substack{\jv,\kv\\J(\jv)=J(\kv)}} \otimes_{i=1}^{2r} \left( \wedge^{\jv(i)}(\ell_{L,i}\otimes W^{\vee}) \otimes \det (\ell_{L,i}\otimes W) \right)
    \otimes \otimes_{i=1}^{2r} \wedge^{\kv(i)}(\ell_{R,i}\otimes W)\right]  \notag \\
    = \det(K \otimes W)^{\vee}
    \ & \otimes \det \EE_L^5 \otimes \det W^{2r}
    \otimes \left[\bigoplus_{\substack{\jv,\kv\\J(\jv)=J(\kv)}} \otimes_{i=1}^{2r} \left(  \ell_{L,i}^{\jv(i)} \otimes \wedge^{\jv(i)} W^{\vee} \right)
    \otimes \otimes_{i=1}^{2r} \left( \ell_{R,i}^{\kv(i)} \otimes \wedge^{\kv(i)}W \right) \right]
    \notag \\
    = \det(K \otimes W)^{\vee} \ & \otimes
    \bigoplus_{J(\jv)=J(\kv)}\phi_*(T_{\jv,\kv}). \notag
\end{align}
The last step uses \eqref{pi_T}.
For each equal-charge pair, the corresponding component
of $F$ is a section of
$\det(K\otimes W)^\vee\otimes\phi_*T_{\jv,\kv}$.
Pullback followed by the evaluation map
$\phi^*\phi_*T_{\jv,\kv}\to T_{\jv,\kv}$
gives exactly $F_{\jv,\kv}$ of \eqref{Fjk}.
For the precise signs used in complementary exterior duality,
see \eqref{eq:global-complementary-duality} and
\eqref{eq:complementary-shuffle} below.

\subsection{Comparison with the derived cone} \label{sec:Comparison}

\begin{theorem}[Comparison with the derived cone]
\label{thm:comparison}
For every equal-charge pair of profiles $\jv,\kv$, the paired cone
$\mathscr C_{\jv,\kv}$ is quasi-isomorphic, over the good locus ${\matchcover}^{\good}$,
to the residue complex in degrees $0,1$:
\begin{equation}\label{eq:cone-residue-comparison}
\mathscr C_{\jv,\kv}\simeq
\left[\Pi(K\otimes W)
\xrightarrow{\Pi f_{\jv,\kv}}\Pi t_{\jv,\kv}\right].
\end{equation}
Here $f_{\jv,\kv}$ is the residue map in sector $\jv,\kv$,
defined in \eqref{fjk}, in the phase-adjusted convention
\eqref{eq:right-phase}.
Under the Berezinian isomorphism induced by this
quasi-isomorphism, the canonical section of
$\mathscr C_{\jv,\kv}$ corresponds to
$F_{\jv,\kv}:=\det f_{\jv,\kv}$.
(To compare with the raw derivative convention used in
Sections~3--7, we identify the source determinant lines
by $\det R_K$, while keeping the quotient determinant
factors fixed. Under this latter identification,
\[
 \det f^{\mathrm{raw}}_{\jv,\kv}
 =
 i^{-q}\det f_{\jv,\kv}\circ\det R_K,
 \qquad q=J(\jv)=J(\kv).
\]
The distinction between these two determinant-line
identifications is explained in Section \ref{Rephasing}.)
\end{theorem}

\begin{proof}
The idea is to eliminate the ordinary cohomology variables
from the paired cone, leaving only the Ramond residues
of pairs of closed forms whose ordinary periods agree.
The left and right quotient constraints will then give
precisely the map $f_{\mathbf j,\mathbf k}$.

We work on the good locus, using the phase-adjusted
right residue convention of \eqref{eq:right-phase}.
The phase-adjusted presentation of the right
reduced-constant complex is obtained from its raw
presentation by the chain isomorphism that is the
identity in degree zero and on the ordinary period
summand in degree one, and multiplication by $i$ on
the right Ramond quotient summand.
The induced Berezinian isomorphism is understood
when comparing canonical sections.
The homology matching identifies the two ordinary
cohomology bundles, which we denote by $\mathbb H$.

We start by spelling out the terms and differential of the paired
cone. By Lemma \ref{lem:period-model}, the reduced-constant complexes on
the two sides have the presentations
\[
B_{\mathbf j,L}\simeq
\left[
\mathscr Z_L\otimes V
\xrightarrow{(p_L,P_{\mathbf j}w_L)}
(\mathbb H_L\otimes V)\oplus
\Pi\widehat Q_{\mathbf j}
\right]
\]
and
\[
B_{\mathbf k,R}\simeq
\left[
\mathscr Z_R\otimes\overline V
\xrightarrow{(p_R,P_{\mathbf k}w_R)}
(\mathbb H_R\otimes\overline V)\oplus
\Pi\widehat Q_{\mathbf k}^{\,c}
\right].
\]
with the terms in degrees zero and one.
Thus each complex records the ordinary periods and
the projected Ramond residues of closed forms.

Recall that
$\Lambda_L=B_{\mathbf j,L}^{\vee}[-1]$ and
$\Lambda_R=B_{\mathbf k,R}^{\vee}[-1]$.
The left dual complex contributes
\[
\begin{array}{ll}
\text{degree }0:
&
(\mathbb H^\vee\otimes W)
\oplus\Pi\widehat Q_{\mathbf j}^{\,\vee},
\\[2pt]
\text{degree }1:
&
\mathscr Z_L^\vee\otimes W,
\end{array}
\]
whereas $\Lambda_R^\vee\simeq B_{\mathbf k,R}[1]$
contributes
\[
\begin{array}{ll}
\text{degree }-1:
&
\mathscr Z_R\otimes W,
\\[2pt]
\text{degree }0:
&
(\mathbb H\otimes W)
\oplus\Pi\widehat Q_{\mathbf k}^{\,c}.
\end{array}
\]

The paired cone is the homotopy fiber of the
topological pairing
$H:\Lambda_L\to\Lambda_R^\vee$.
Consequently, its degree-zero term consists of the
degree-zero term of $\Lambda_L$ together with the
degree-minus-one term of $\Lambda_R^\vee$.
Its degree-one term consists of the corresponding
degree-one and degree-zero terms. Explicitly, these are
\[
\begin{aligned}
\mathscr C_{\mathbf j,\mathbf k}^{\,0}
={}&
(\mathbb H^\vee\otimes W)
\oplus(\mathscr Z_R\otimes W)
\oplus\Pi\widehat Q_{\mathbf j}^{\,\vee},
\\
\mathscr C_{\mathbf j,\mathbf k}^{\,1}
={}&
(\mathbb H\otimes W)
\oplus\Pi\widehat Q_{\mathbf k}^{\,c}
\oplus(\mathscr Z_L^\vee\otimes W).
\end{aligned}
\]

These summands have a direct interpretation.
A degree-zero element consists of an auxiliary
topological variable $h$, a right closed form $z_R$,
and a dual left quotient variable $\lambda$.
The three degree-one components record, respectively,
the topological comparison, the right Ramond quotient
constraint, and the dual left period/residue condition.

In this ordering, the differential of the paired cone
sends 
\[
(h,z_R,\lambda) \mapsto 
\left(
J_0h+p_Rz_R,\;
P_{\mathbf k}w_Rz_R,\;
-p_L^\vee h-w_L^\vee P_{\mathbf j}^\vee\lambda
\right).
\]
Equivalently, it is given by the matrix:
\[
D=
\begin{pmatrix}
J_0 & p_R & 0\\
0 & P_{\mathbf k}w_R & 0\\
-p_L^\vee & 0 & -w_L^\vee P_{\mathbf j}^\vee
\end{pmatrix}.
\]
Here $J_0=\sigma^{-1}$ is the inverse ordinary
intersection pairing. All period and residue maps are
tensored with the appropriate identity on $W$.
In the lower-right block, 
$P_{\mathbf j}^\vee: \widehat Q_{\mathbf j}^{\,\vee}
\to \EE_L^{\,\vee}\otimes V^\vee
\simeq\EE_L^{\,\vee}\otimes W$ 
is the dual of the left
projected residue map from \eqref{eq:Qhat}. 
The quadratic form $q_L$ identifies the
dual map $P_{\mathbf j}^{\vee}$ with the inclusion
$i_{\mathbf j}:\widehat Q_{\mathbf j}^{\,\vee}
\hookrightarrow X_L$, so we can factor
$P_{\mathbf j}^{\vee}=q_Li_{\mathbf j}$.
The lower-right block can therefore be written
$-w_L^\vee q_Li_{\mathbf j}$.
This form will allow us to use the Lagrangian
exact sequence \eqref{eq:lagrangian-sequence} below.

The first component combines the auxiliary topological
variable with the ordinary periods of the right form.
The second imposes the right Ramond constraint.
The third records the corresponding condition on the
left, expressed initially in the dual space of closed
forms. The minus signs are those of the shifted cone
and graded duality, with the conventions of Section \ref{order}.

\paragraph{Eliminating ordinary topology.}
Since $J_0$ is an isomorphism, we can eliminate $h$
against the first target summand. Solving
$J_0h+p_Rz_R=0$ gives
$h=-\sigma p_Rz_R$.
Substitution into the remaining components leaves
the equivalent two-term complex:
\[
(\mathscr Z_R\otimes W)
\oplus\Pi\widehat Q_{\mathbf j}^{\,\vee}
\to
\Pi\widehat Q_{\mathbf k}^{\,c}
\oplus(\mathscr Z_L^\vee\otimes W).
\]
with differential
\begin{equation} \label{elim_diff}
(z_R,\lambda)\longmapsto
\left(P_{\mathbf k}w_Rz_R,\;
p_L^\vee\sigma p_Rz_R
-w_L^\vee P_{\mathbf j}^\vee\lambda
\right).
\end{equation}
Thus the auxiliary topological variable has disappeared.
What's left is a right Ramond constraint and a condition
taking values in $\mathscr Z_L^\vee\otimes W$.

\paragraph{Interpreting the dual left condition.}
This is the key geometric step.
Recall the exact Lagrangian sequence \eqref{eq:lagrangian-sequence},
tensored with $W$:
\[
0\longrightarrow \mathscr Z_L\otimes W
\xrightarrow{(p_L,w_L)}
(\mathbb H\otimes W)\oplus\Pi X_L
\xrightarrow{\chi_L}
\mathscr Z_L^\vee\otimes W
\longrightarrow 0.
\]
Here $X_L=\mathcal E_L\otimes W$, and $\chi_L$
pairs an ordinary period/residue vector with
the full period vectors of left closed forms.

By the definition of
$i_{\mathbf j}:\widehat Q_{\mathbf j}^{\,\vee}
\hookrightarrow X_L$, the second component
of \eqref{elim_diff} is exactly
\[
\chi_L(p_Rz_R,i_{\mathbf j}\lambda).
\]
Exactness of the Lagrangian sequence says that
this expression vanishes precisely when there
exists a left closed form $z_L$ satisfying
\[
p_Lz_L=p_Rz_R,
\qquad
w_Lz_L=i_{\jv}\lambda.
\]

Thus the dual left condition has a simple meaning:
the right closed form can be paired with a left
closed form having the same ordinary periods,
whose Ramond residue belongs to $I_{\mathbf j}:=
 i_{\jv}(\widehat Q_{\jv}^{\,\vee})$.

To preserve both kernels and cokernels, we implement
this observation using the exact Lagrangian sequence.
Replacing the target $\mathscr Z_L^\vee\otimes W$
by its two-term presentation introduces $z_L$
as an additional source variable. We obtain
\[
(\mathscr Z_L\oplus\mathscr Z_R)\otimes W
\oplus\Pi\widehat Q_{\mathbf j}^{\,\vee}
\to
(\mathbb H\otimes W)\oplus\Pi X_L
\oplus\Pi\widehat Q_{\mathbf k}^{\,c},
\]

\begin{equation} \label{two_step}
(z_L,z_R,\lambda)\longmapsto
\left(
p_Lz_L-p_Rz_R,\;
w_Lz_L-i_{\mathbf j}\lambda,\;
P_{\mathbf k}w_Rz_R
\right).
\end{equation}

We have now expressed the paired cone entirely in
terms of closed forms, their ordinary periods,
and their Ramond residues.

\paragraph{Imposing the quotient constraints and
matching the periods.}
The variable $\lambda$ enters \eqref{two_step} only through
the subbundle inclusion $i_{\mathbf j}$.
Since its image is $I_{\mathbf j}\subset X_L$,
we may cancel this source summand against
$\Pi I_{\mathbf j}$ in the target.
The effect is to delete $\Pi\widehat Q_{\mathbf j}^{\,\vee}$
and replace the left residue space
$X_L$ by $X_L/I_{\mathbf j}$.

The remaining complex 
\[
(\mathscr Z_L\oplus\mathscr Z_R)\otimes W
\to
(\mathbb H\otimes W)\oplus \Pi(X_L/I_{\mathbf j})
\oplus\Pi\widehat Q_{\mathbf k}^{\,c},
\]
has differential
\[
(z_L,z_R)\longmapsto
\left(
p_Lz_L-p_Rz_R,\;
w_Lz_L\bmod I_{\mathbf j},\;
P_{\mathbf k}w_Rz_R
\right).
\]
The first component is the period-matching map
\[
M:\mathscr Z_L\oplus\mathscr Z_R
\longrightarrow\mathbb H,\qquad
M(z_L,z_R)=p_Lz_L-p_Rz_R.
\]
By Proposition \ref{prop:K} and the discussion preceding it, 
$M$ is surjective on the good locus, and its kernel 
$\Pi K = \ker M$ is locally free of rank $0|2r$.
Our complex therefore becomes:

\[
\Pi(K\otimes W)\longrightarrow
\Pi\bigl((X_L/I_{\mathbf j})
\oplus\widehat Q_{\mathbf k}^{\,c}\bigr),
\]
and on a pair of matched residues $(x_L,x_R)$
it is given by
\[
(x_L,x_R)\longmapsto
(x_L\bmod I_{\mathbf j},P_{\mathbf k}x_R).
\]
This is precisely $\Pi f_{\mathbf j,\mathbf k}$.
We have therefore obtained the claimed
quasi-isomorphism
\[
\mathscr C_{\mathbf j,\mathbf k}\simeq
\left[
\Pi(K\otimes W)
\xrightarrow{\Pi f_{\mathbf j,\mathbf k}}
\Pi t_{\mathbf j,\mathbf k}
\right].
\]

\paragraph{Compatibility of Berezinian sections.}
Every elimination above cancels a locally split
acyclic two-term complex. Such a complex has a
canonical Berezinian trivialization.
The replacement using the Lagrangian exact sequence
likewise induces the canonical determinant-line
identification. Indeed, exactness of
\eqref{eq:lagrangian-sequence} gives, with the prescribed order,
\[
\Ber(\mathscr Z_L^\vee\otimes W)^{-1}
\simeq\Ber(\mathscr Z_L\otimes W)
\otimes\Ber((\mathbb H\otimes W)\oplus\Pi X_L)^{-1}.
\]
This is exactly the Berezinian contribution of the added
source and target terms in \eqref{two_step}.
With the ordering and sign conventions
of Section \ref{order}, these identifications match the
canonical section of the paired cone to that of the
remaining residue complex.

The source of $f_{\mathbf j,\mathbf k}$ has rank $10r$,
while its target has rank
$10r-J(\mathbf j)+J(\mathbf k)$.
For equal-charge profiles these ranks agree.
Both terms of the remaining complex are purely odd,
so Lemma \ref{lem:det-section}
identifies its canonical Berezinian
section with the ordinary determinant
$F_{\mathbf j,\mathbf k} = \det f_{\mathbf j,\mathbf k}$.
\end{proof}

\subsection{Rephasing} \label{Rephasing}

Theorem \ref{thm:comparison} compares determinant \emph{lines}. To identify the
components of the measure in the raw convention of
\eqref{eq:mu-q}, we must also compare the residue normalizations.

\begin{lemma}[Right rephasing and the determinant components]
\label{lem:phase-comparison}
Let $\bmu_{\jv,\kv}^{\rm raw}$ be the coefficient obtained from
the intrinsic cone in the raw derivative frames. For
$J(\jv)=J(\kv)=q$, the determinant of the phase-adjusted
residue comparison represents $i^q\bmu_{\jv,\kv}^{\rm raw}$,
up to the same nonzero scalar independent of $q,\jv,\kv$.
Choosing this common scalar to leave charge $s$ unchanged gives
the weight $i^{q-s}$ of \eqref{eq:phase-weight}.
\end{lemma}

\begin{proof}
Let $\EE^{\mathrm{tot}}=\EE_L\oplus\EE_R$ and let
\[
 R=\id_{\EE_L}\oplus i\,\id_{\EE_R}
\]
be the residue rephasing automorphism. 
Let $K_{\rm raw}$ be the image of the period-matching kernel
under $(w_L^{\rm raw},w_R^{\rm raw})$. The normalized image
is $K=R(K_{\rm raw})$, so restriction of $R\otimes\id_W$
gives an isomorphism
\[
 R_K:K_{\rm raw}\otimes W\xrightarrow{\sim}K\otimes W.
\]
Keep the target bundle $t_{\jv,\kv}$ fixed, and let
\[
 R_q:=\id_{X_L/I_{\jv}}\oplus i\,\id_{\Qhat_{\kv}^{c}}.
\]
Thus $R_q$ acts as the identity on the left target summand and
as multiplication by $i$ on the right target summand.
Define $f^{\rm raw}_{\jv,\kv}$ by the formula
\eqref{fjk} on $K_{\rm raw}$, and let
$f^{\rm norm}_{\jv,\kv}=f_{\jv,\kv}$ be the result of the corresponding projection
on $K$. They fit into
\begin{equation}\label{eq:rephasing-square}
\begin{array}{ccc}
 K_{\rm raw}\otimes W
 &\xrightarrow{\ f^{\rm raw}_{\jv,\kv}\ }&t_{\jv,\kv}\\[5pt]
 \big\downarrow\scriptstyle R_K&&
 \big\downarrow\scriptstyle R_q\\[5pt]
 K\otimes W
 &\xrightarrow{\ f^{\rm norm}_{\jv,\kv}\ }&t_{\jv,\kv}.
\end{array}
\end{equation}
Indeed, the left projection is unchanged, and the right projection
satisfies $P_{\kv}(ix_R)=iP_{\kv}(x_R)$.

Taking top exterior powers gives an equality of maps from
$\det(K_{\rm raw}\otimes W)$ to $\det t_{\jv,\kv}$:
\begin{equation}\label{eq:rephasing-det-square}
 \det(f^{\rm norm}_{\jv,\kv})\circ\det(R_K)
 =\det(R_q)\circ\det(f^{\rm raw}_{\jv,\kv})
 =i^q\det(f^{\rm raw}_{\jv,\kv}).
\end{equation}
The exponent is $q$ because only the right target summand is
rescaled, and that summand has rank $q$. Since the
square consists of bundle maps, the identity holds over nilpotent
bases and at singular residue determinants. Multiplication of all
components by the common scalar $i^{-s}$ restores the balanced
component to its raw normalization and yields $i^{q-s}$.
The sign line bundles $\ell_i$ keep their original quadratic forms and
$\pm1$ transition functions throughout; the factor $i$ compares
two complex residue normalizations.
\end{proof}

\subsection{Group-theoretic invariance}\label{sec:clifford}

Starting from a finite dimensional vector space $W$, 
we have a non-degenerate symmetric pairing on $W \oplus W^{\vee}$,
hence an orthogonal group $SO(W \oplus W^{\vee})$, its double cover 
$Spin(W \oplus W^{\vee})$, and their Lie algebra 
$\mathfrak{so}(W\oplus W^{\vee})$. 
The latter comes with a decomposition
\[
\mathfrak{so}(W\oplus W^{\vee})
=\bigwedge^2W\oplus\mathfrak{gl}(W)\oplus\bigwedge^2W^{\vee}.
\]

The spin representation of this algebra (or of its Spin group)
acts on the exterior algebra $\bigwedge^\bullet(W)$.
As recalled in section \ref{spin}, the action of
$\GL(W)$ on $\bigwedge^\bullet W$ must be multiplied by the inverse
square root of its determinant. 

Given a second vector space (or more generally, a vector bundle) 
$(E,q)$ with a nondegenerate symmetric pairing,
we  get another vector space $E \otimes (W\oplus W^{\vee})$ 
with an induced nondegenerate symmetric pairing.
The Fock representation of $\mathfrak{so}(W\oplus W^{\vee})$ on the exterior algebra
$\bigwedge^\bullet(E\otimes W)$ is the restriction to 
$\mathfrak{so}(W\oplus W^{\vee})$
of the spinor representation of 
$\mathfrak{so}(E \otimes (W\oplus W^{\vee}))$.
The following lemma is a special case of Howe's 
orthogonal/orthogonal duality, cf. \cite{H89,N20,Wey03}.

\begin{lemma}\label{lem:clifford-invariant}
Let $(E,q)$ be a nondegenerate symmetric bundle of rank $2d$
over a complex superbase, and let $K\subset E$ be a purely even
rank-$d$ maximal isotropic subbundle. For a five-dimensional
maximal isotropic polarization $W$ of the ten-dimensional quadratic target $W\oplus W^\vee$, the inclusion $K\otimes W\hookrightarrow E\otimes W$
defines a canonical tensor
\[
F\in(\det K)^{-5}\otimes(\det W)^{-d}
\otimes\bigwedge^{5d}(E\otimes W).
\]
This $F$ is invariant under the
spacetime Lie algebra
$\mathfrak{so}(W\oplus W^{\vee})$
in its Fock realization on $\bigwedge^\bullet(E\otimes W)$.
\end{lemma}

\begin{remark}
The Fock representation includes the determinant character, 
so the trace correction is counted once. This is further clarified in the next subsection.
\end{remark}

\begin{proof}
Choose locally an isotropic complement $K'$ to $K$. Such a
complement is obtained from any complementary subbundle by
subtracting half of its self-pairing, using the perfect pairing
between $K$ and the complement. Thus
$E=K\oplus K'$ and the inverse quadratic form is a sum of
terms with one vector in $K$ and the other in $K'$.

For $u\wedge v\in\bigwedge^2W$, the creation action wedges
with the image of $q^{-1}\otimes(u\wedge v)$ in
$\bigwedge^2(E\otimes W)$. Every term has a factor in
$K\otimes W$ and hence wedges to zero with its top exterior
power. The contraction action of an element of
$\bigwedge^2W^\vee$ pairs two $E$ factors by $q$.
On the top wedge of $K\otimes W$ every such pairing is zero.

Finally, $A\in\mathfrak{gl}(W)$ acts on
$\det(K\otimes W)$ by $d\operatorname{Tr}(A)$: there are
$d$ copies of the target space. The character $(\det W)^{-d}$
cancels this action. The factor $(\det K)^{-5}$
is spacetime-trivial. These are bundle-map identities over the
local coefficient ring, so they include every nilpotent
coefficient on the superbase.
\end{proof}

\subsection{A common determinant comparison and the spin intertwiner.}\label{comparison}
We make explicit the compatibility between the determinant line bundle
identifications of Sections~5--7 and the exterior construction.
Throughout this discussion we work on ${\matchcover^{\good}}$ and put
\[
 m=2r,\qquad N_0=5m=10r,\qquad s=5r,\qquad
 W=\overline V\simeq V^\vee.
\]
We write $\Delta_W=\det W=\overline{\Delta_V}$ for the right target determinant.
All tensor products of determinant line bundles are graded, with the ordering
of Section~2.4 and the ordinary determinant convention of Lemma \ref{lem:det-section}
and Remark \ref{reversal}.

Write
\[
 \mathcal L=
 (K_{{\M}}\boxtimes K_{{\M}^c})
 \otimes
 \bigl(\mathcal P_{\mathrm{NS}}^{-1}
       \boxtimes(\mathcal P_{\mathrm{NS}}^c)^{-1}\bigr),
 \qquad
 \mathcal S=
 \bigotimes_{i=1}^{m}S_{L,i}\otimes
 \bigotimes_{i=1}^{m}S_{R,i}^{c}.
\]
The fixed Hermitian trivializations of the paired target determinant
lines will always be understood. They are the same trivializations
used in Sections~5--7.

\smallskip
\noindent\emph{The exterior-duality convention.}
Put $X_L=\mathcal E_L\otimes W$ and
$X_R=\mathcal E_R\otimes W$. We use complementary duality on the
\emph{whole} left residue space:
\begin{equation}\label{eq:global-complementary-duality}
 \begin{split}
 d_a:\bigwedge^a X_L&\longrightarrow
       \det X_L\otimes\bigwedge^{N_0-a}X_L^\vee,\\
 d_a(x)(\lambda)&=\lambda\wedge x,
 \qquad \lambda\in\bigwedge^{N_0-a}X_L.
 \end{split}
\end{equation}
Here the last formula uses the natural evaluation of an
exterior covector on an exterior vector. This is the
subobject-before-quotient convention: if
$I\subset X_L$, $\lambda\in\det I$, and $x$ lifts an element of
$\det(X_L/I)$, the corresponding element of $\det X_L$ is
$\lambda\wedge x$.

We then decompose into the ordered puncture factors, retaining every
graded interchange. For example, if the complementary left degrees
are $a_i=5-j_i$, the shuffle from
$\lambda_1\wedge\cdots\wedge\lambda_m\wedge
 x_1\wedge\cdots\wedge x_m$ to the products
$\lambda_i\wedge x_i$ has sign
\begin{equation}\label{eq:complementary-shuffle}
 (-1)^{\sum_{i<h}(5-j_i)j_h}.
\end{equation}
Formula~\eqref{eq:global-complementary-duality}, followed by the
graded ordered decomposition, fixes these signs without separate
choices for the different profiles.

Let $K_{\mathrm{raw}}$ be the image of the period-matching kernel
under the raw residue maps, and let
$K=(1\oplus i)K_{\mathrm{raw}}$. Define
\[
 \mathcal L_{\mathrm{res}}^{\mathrm{raw}}
   =\det(K_{\mathrm{raw}}\otimes W)^{-1}\otimes\det X_L,
 \qquad
 \mathcal L_{\mathrm{res}}
   =\det(K\otimes W)^{-1}\otimes\det X_L.
\]
Equivalently,
\[
 \mathcal L_{\mathrm{res}}^{\mathrm{raw}}
   =(\det\mathcal E_L)^5\otimes(\det K_{\mathrm{raw}})^{-5},
 \qquad
 \mathcal L_{\mathrm{res}}
   =(\det\mathcal E_L)^5\otimes(\det K)^{-5}.
\]
These lines have trivial spacetime action. Complementary duality,
the quadratic identifications of the Ramond sign lines, and the fixed
half-determinant trivializations define maps
\[
 \mathcal D_{\mathrm{raw}}(F_{\mathrm{raw}})
       \in\mathcal L_{\mathrm{res}}^{\mathrm{raw}}\otimes\mathcal S,
 \qquad
 \mathcal D(F)\in\mathcal L_{\mathrm{res}}\otimes\mathcal S.
\]
Their components have equal charge, since a component of left and
right exterior degrees $a,b$ goes to total puncture degrees
$N_0-a,b$, and $a+b=N_0$ for the tensors in question.

\begin{proposition}[Simultaneous normalization]
\label{prop:simultaneous-normalization}
There is a single isomorphism of scalar lines
\[
 \Phi:\mathcal L_{\mathrm{res}}\xrightarrow{\sim}\mathcal L,
\]
independent of $\mathbf j,\mathbf k$, such that
\begin{equation}\label{eq:exact-normalized-components}
 (\Phi\otimes 1)\mathcal D(F)
   =\sum_{q=0}^{N_0}\ \sum_{J(\mathbf j)=J(\mathbf k)=q}
          i^{q-s}{\bmu}_{\mathbf j,\mathbf k}
   ={\muhat}.
\end{equation}
The coefficients on the right are exactly those of Sections~5--7.
\end{proposition}

\begin{proof}
We first compare all profiles in raw residue frames. Put
\[
 \mathcal L_0=\operatorname{Ber}{\mathscr C}_{\mathbf0,\mathbf0},
 \qquad
 \mathcal Q_{\mathbf j,\mathbf k}
       ={\scrR}_{\mathbf j}\otimes{\scrR}_{\mathbf k}^{c}.
\]
As usual, bundles on the base are pulled back to the relevant
quotient Grassmannians. Using the discussion of the normalization 
of the ordered coefficient lines in Remark \ref{normalization},
duality and the fixed order, give the isomorphisms used in
Sections~5--7:
\begin{equation}\label{eq:common-coefficient-line}
 a_{\mathbf j,\mathbf k}:
 \operatorname{Ber}{\mathscr C}_{\mathbf j,\mathbf k}
   \xrightarrow{\sim}
 \mathcal L_0\otimes\mathcal Q_{\mathbf j,\mathbf k}.
\end{equation}
In particular,
\[
 \mathcal L_0\simeq
 (\lambda_L^5\boxtimes\lambda_R^5)
 \otimes(\Delta_V\otimes\Delta_W)^{-g-r}.
\]
Restoring constants, applying the Mumford isomorphisms, and using
the fixed target determinant normalizations therefore give one
isomorphism
\[
 \Gamma:\mathcal L_0\xrightarrow{\sim}\mathcal L.
\]
The passage from $\mathcal Q_{\mathbf j,\mathbf k}$ to the
puncture spinor factors uses the same half-determinant
identifications as in \eqref{eq:R-to-T}; their combined target factor is
independent of the profiles.

The raw version of the complex comparison in Theorem~8.2 at
$(\mathbf0,\mathbf0)$ gives an isomorphism of lines
\[
 c_0:\mathcal L_0\xrightarrow{\sim}
           \mathcal L_{\mathrm{res}}^{\mathrm{raw}}.
\]
This defines $c_0$ even when the zero-profile determinant section
vanishes. We claim that the comparison for every equal-charge
pair fits into the following commutative square:
\begin{equation}\label{eq:common-determinant-square}
\begin{array}{ccc}
 \operatorname{Ber}{\mathscr C}_{\mathbf j,\mathbf k}
   &\xrightarrow{\ a_{\mathbf j,\mathbf k}\ }&
 \mathcal L_0\otimes\mathcal Q_{\mathbf j,\mathbf k}\\[3pt]
 {\scriptstyle c_{\mathbf j,\mathbf k}}\big\downarrow
   &&\big\downarrow{\scriptstyle c_0\otimes 1}\\[3pt]
 \mathcal L_{\mathrm{res}}^{\mathrm{raw}}
       \otimes\mathcal Q_{\mathbf j,\mathbf k}
   &=&
 \mathcal L_{\mathrm{res}}^{\mathrm{raw}}
       \otimes\mathcal Q_{\mathbf j,\mathbf k}.
\end{array}
\end{equation}
Here the lower left line is the determinant line of the raw
residue complex, with the prescribed order of its quotient
factors. We prove the square before taking determinant
sections, and then check its compatibility with those sections.

Write $P=\widehat Q_{\mathbf j}$ and
$Q=\widehat Q_{\mathbf k}^{c}$.
Perform the eliminations in Theorem~8.2 in the following order:
eliminate ordinary topology, use the left Lagrangian exact
sequence, and eliminate the period-matching map, retaining
the left dual quotient variable. These operations give the
extended residue complex
\begin{equation}\label{eq:extended-residue-complex}
 \mathcal E_{\mathbf j,\mathbf k}=
 \left[
  \Pi A\oplus(\Pi P)^\vee\longrightarrow\Pi X_L\oplus\Pi Q
 \right],
 \qquad A=K_{\mathrm{raw}}\otimes W,
\end{equation}
whose differential is
\[
 (a,\lambda)\longmapsto
   \bigl(f_L(a)-i_{\mathbf j}\lambda,\ f_R(a)\bigr).
\]
Here $f_L$ is the left residue projection and $f_R$ is the
right residue projection followed by the quotient onto $Q$.

The compatibility with the quotient factors can be checked
at the level of complexes. Both the original cone
${\mathscr C}$ and the extended complex $\mathcal E$ have
short exact sequences of their displayed presentations
\begin{equation}\label{eq:quotient-comparison-sequences}
 \begin{split}
 0&\longrightarrow{\mathscr C}_{\mathbf0,\mathbf k}
   \longrightarrow{\mathscr C}_{\mathbf j,\mathbf k}
   \longrightarrow(\Pi P)^\vee[0]\longrightarrow0,\\
 0&\longrightarrow\Pi Q[-1]
   \longrightarrow{\mathscr C}_{\mathbf j,\mathbf k}
   \longrightarrow{\mathscr C}_{\mathbf j,\mathbf0}
   \longrightarrow0,
 \end{split}
\end{equation}
and the identical sequences with ${\mathscr C}$ replaced by
$\mathcal E$. The first adds the left dual quotient in the
source; the second adds the right quotient in the target.
Here are the chain maps underlying this compatibility. In the first
elimination the inclusion into the original cone reinstates the ordinary
variable $h=-\sigma p_Rz_R$ in degree zero and inserts a zero in the
ordinary target in degree one. Its cokernel is the contractible $J_0$
block. Next map the enlarged presentation \eqref{two_step} back to
\eqref{elim_diff} by
\[
 (z_L,z_R,\lambda)\longmapsto(z_R,\lambda),\qquad
 (h,x,y)\longmapsto(y,-\chi_L(h,x)).
\]
Indeed $\chi_L(p_Lz_L,w_Lz_L)=0$, so the second target component of
the composite is $\chi_L(p_Rz_R,i_{\mathbf j}\lambda)$, with the sign
of \eqref{elim_diff}. The kernel is the acyclic complex
$\mathscr Z_L\otimes W\xrightarrow{(p_L,w_L)}\ker\chi_L$.
Finally restrict the source to the kernel of ordinary period matching,
keeping $\lambda$, and omit the corresponding ordinary target. The
quotient differential is the isomorphism induced by the surjection
$M$ onto $\HH$ (tensored with $W$). In all three maps $\lambda$ is
carried identically in the left quotient and $y$ identically in the
right quotient. Thus the comparison respects both exact sequences
before passage to their determinant lines.
Applying the graded determinant functor therefore gives the same
factorization by ${\scrR}_{\mathbf j}$ and
${\scrR}_{\mathbf k}^{c}$ on both sides. In particular,
the scalar-line part is the zero-profile map $c_0$, rather
than a separately chosen isomorphism for each profile.

We check the sign in the final cancellation explicitly.
For equal charge, $P,Q$ both have rank $q$, while
$A,X_L$ both have the even rank $N_0$.
Choose a splitting
$X_L=i_{\mathbf j}(P^\vee)\oplus T$, with the subobject
first. The differential in
\eqref{eq:extended-residue-complex} then has matrix
\[
 D_{\mathrm{ext}}=
 \begin{pmatrix}
  a_I&-1_q\\
  a_T&0\\
  b&0
 \end{pmatrix}.
\]
Moving the last $q$ columns past the first $N_0$ columns
and expanding along the $-1_q$ block gives
\begin{equation}\label{eq:dual-quotient-cancellation-sign}
 \det D_{\mathrm{ext}}
    =(-1)^{N_0q+q}\det\begin{pmatrix}a_T\\b\end{pmatrix}
    =(-1)^q\det f_{\mathbf j,\mathbf k}^{\mathrm{raw}}.
\end{equation}

There is an equally important determinant-line interchange.
By Lemma~5.1, the ordinary determinant is written in
\[
 \det(X_L\oplus Q)\otimes\det(A\oplus P^\vee)^{-1},
\]
with the target determinant first. If $a,x,p,v$ are
local determinant frames for $A,X_L,P,Q$, its ordered
frame is
\[
 \tau_{\mathrm{ext}}=x\otimes v\otimes p\otimes a^{-1}.
\]
The corresponding frame in the common scalar line tensored
with the ordered quotient lines is
\[
 \tau_{\mathrm{coeff}}=a^{-1}\otimes x\otimes p\otimes v.
\]
The factors $a,x$ have even parity $N_0$, while $p,v$ each
have parity $q$. Moving between these two orders therefore
gives precisely
\begin{equation}\label{eq:determinant-frame-interchange}
 \tau_{\mathrm{ext}}\longmapsto
        (-1)^{q^2}\tau_{\mathrm{coeff}}
        =(-1)^q\tau_{\mathrm{coeff}}.
\end{equation}
This is the interchange sign of Remark~5.2; it must not be
omitted when interpreting an ordinary determinant as a
section of the graded coefficient line.
The signs in \eqref{eq:dual-quotient-cancellation-sign}
and \eqref{eq:determinant-frame-interchange} cancel.
Thus the canonical section of the extended complex maps to
$\det f_{\mathbf j,\mathbf k}^{\mathrm{raw}}$, with no
remaining profile-dependent sign. This proves
\eqref{eq:common-determinant-square} and its compatibility
with the canonical sections.

All these comparisons use maps of complexes, invertible
block eliminations, and polynomial determinant identities.
They remain valid when the residue determinant vanishes.
Evaluation on the quotient Grassmannians, with
\eqref{eq:global-complementary-duality}, gives the corresponding
components of $\mathcal D_{\mathrm{raw}}(F_{\mathrm{raw}})$.
Borel--Weil and \eqref{eq:common-determinant-square} therefore give
\begin{equation}\label{eq:raw-common-comparison}
 (\Gamma c_0^{-1}\otimes 1)
       \mathcal D_{\mathrm{raw}}(F_{\mathrm{raw}})
   =\sum_{J(\mathbf j)=J(\mathbf k)}{\bmu}_{\mathbf j,\mathbf k}.
\end{equation}

It remains to rephase. Restriction of $1\oplus i$ gives
$R_K:K_{\mathrm{raw}}\otimes W\xrightarrow{\sim}K\otimes W$
and hence one isomorphism
\[
 R_K^*:\mathcal L_{\mathrm{res}}
       \xrightarrow{\sim}\mathcal L_{\mathrm{res}}^{\mathrm{raw}}.
\]
The determinant square \eqref{eq:rephasing-square} gives, in charge $q$,
\[
 \det(f_{\mathbf j,\mathbf k})\circ\det(R_K)
     =i^q\det(f_{\mathbf j,\mathbf k}^{\mathrm{raw}}).
\]
Thus define
\begin{equation}\label{eq:single-scalar-line-isomorphism}
 \Phi=i^{-s}\,\Gamma\circ c_0^{-1}\circ R_K^*.
\end{equation}

Since complementary duality on the left does not change
the right exterior degree, the determinant identity above
gives, in charge $q$,
\[
 (R_K^*\otimes 1)\mathcal D(F)_q
 =
 i^q\mathcal D_{\mathrm{raw}}(F_{\mathrm{raw}})_q.
\]
Consequently, by 
\eqref{eq:raw-common-comparison} and
\eqref{eq:single-scalar-line-isomorphism},
\[
 \begin{aligned}
 (\Phi\otimes 1)\mathcal D(F)_q
 &=
 i^{q-s}(\Gamma c_0^{-1}\otimes 1)
 \mathcal D_{\mathrm{raw}}(F_{\mathrm{raw}})_q\\
 &=i^{q-s}{\bmu}_q.
 \end{aligned}
\]
Summing over all charges proves \eqref{eq:exact-normalized-components}.

Every operation is
compatible with changes of frames and base change. In
particular, the comparison holds over the full good superbase,
including nilpotent coefficients and vanishing residue
determinants.
\end{proof}

\paragraph{The explicit spin intertwiner.}
To state an intertwining identity, extend $\mathcal D$ to all
exterior degrees. Put
\[
 \mathcal H=(\det K)^{-5}\otimes(\det W)^{-2r}
                  \otimes\bigwedge^\bullet(X_L\oplus X_R).
\]
We let $\rho_F$ be the Fock action for
$q_L\oplus(-q_R)$, using $W$ as target polarization.
The character $(\det W)^{-2r}$ supplies the trace correction
once: the action on the exterior factor in this notation is
the natural exterior action.
The construction above gives
\[
 \mathcal D:\mathcal H\xrightarrow{\sim}
             \mathcal L_{\mathrm{res}}\otimes\mathcal S.
\]
Write $\rho_{\mathrm{punct}}$ for the diagonal puncture action,
with the compact conjugate representation on the right, as in
Section \ref{spin}.

Use the physical decomposition
\[
 \mathfrak{so}(V\oplus W)
    =\bigwedge^2 V\oplus\mathfrak{gl}(V)\oplus\bigwedge^2 W.
\]
For $A\in\mathfrak{gl}(V)$, the source action is
\[
 \rho_F(A)=(-A^t)_{\mathrm{ext},L}
             +(-A^t)_{\mathrm{ext},R}+2r\operatorname{Tr}A.
\]
Complementary duality contributes $-2r\operatorname{Tr}A$
on the left determinant factor. The resulting action is
$A_{\mathrm{ext},L}-(A^t)_{\mathrm{ext},R}$, exactly the
puncture action: its left and right half-determinant
characters cancel. Therefore
\[
 \mathcal D\rho_F(A)
     =(1\otimes\rho_{\mathrm{punct}}(A))\mathcal D.
\]

For the other two summands, complementary duality satisfies
\[
 d\,\varepsilon_u\varepsilon_v
      =-\iota_u\iota_v\,d,
 \qquad
 d\,\iota_\alpha\iota_\beta
      =-\varepsilon_\alpha\varepsilon_\beta\,d.
\]
Contractions are written in the indicated order. Under the
compact conjugate representation, double creation on $V$
becomes double contraction on $W$, and conversely, with no
additional minus sign in that same order. The difference
form contributes the minus sign on the right source action.
For example, an element $B\in\bigwedge^2V$ acts on the source
by $I_L(B)-I_R(B)$ and on the puncture factors by
$C_L(B)+I_R(B)$, where $C$ and $I$ denote the corresponding
double creation and contraction operators, summed over
punctures. Hence
\begin{equation}\label{eq:complement-generator-identities}
 \begin{aligned}
 \mathcal D\rho_F(B)
   &=-(1\otimes\rho_{\mathrm{punct}}(B))\mathcal D,
      &&B\in\bigwedge^2V,\\
 \mathcal D\rho_F(C)
   &=-(1\otimes\rho_{\mathrm{punct}}(C))\mathcal D,
      &&C\in\bigwedge^2W.
 \end{aligned}
\end{equation}

Define on total exterior degree $n$
\begin{equation}\label{eq:full-spin-intertwiner}
 \mathcal T\big|_{\bigwedge^n(X_L\oplus X_R)}
       =i^{N_0-n}\mathcal D.
\end{equation}
The two off-diagonal Lie algebra summands change $n$ by two,
so this factor supplies precisely the signs in
\eqref{eq:complement-generator-identities}. We obtain the
explicit identities
\begin{equation}\label{eq:lie-spin-intertwining}
 \mathcal T\rho_F(X)
    =(1\otimes\rho_{\mathrm{punct}}(X))\mathcal T,
 \qquad X\in\mathfrak{so}(V\oplus W),
\end{equation}
and, since the actions integrate to the connected spin group,
\begin{equation}\label{eq:group-spin-intertwining}
 \mathcal T\rho_F(g)
    =(1\otimes\rho_{\mathrm{punct}}(g))\mathcal T,
 \qquad g\in\operatorname{Spin}(10).
\end{equation}
The tensor $F$ has exterior degree $N_0$, so
$\mathcal T(F)=\mathcal D(F)$.
Lemma~8.4 and Proposition~\ref{prop:simultaneous-normalization}
therefore imply
\[
 (1\otimes\rho_{\mathrm{punct}}(g)){\muhat}
   =(\Phi\otimes1)\mathcal T\rho_F(g)F
   =(\Phi\otimes1)\mathcal T(F)
   ={\muhat}.
\]
The corresponding infinitesimal identity is the asserted
spacetime Ward identity. Notice that
$i^{N_0-n}$ is identically one on the whole equal-charge
subspace. It changes none of the weights $i^{q-s}$ in (7.4),
which have already been accounted for by
\eqref{eq:single-scalar-line-isomorphism}.

\subsection{Invariance of the measure}
\label{sec:ward-subsection}

\begin{theorem}[All-orders spacetime Ward identity]
\label{thm:Ward}
The equal-charge tensor $\muhat$ satisfies
\begin{equation}\label{eq:full-Ward}
\left(\sum_i\rho_i(X)+\sum_i\rho_i^c(X)\right)\muhat=0,
\qquad X\in\mathfrak{spin}(10),
\end{equation}
on all of ${\matchcover}$. Equivalently, the identity holds for the
complexified Lie algebra with the conjugate action described above.
\end{theorem}

\begin{proof}
For $r=0$ there is nothing to prove. For $r>0$ we can
work on ${\matchcover}^{\good}$. Proposition~\ref{prop:K} gives
the maximal isotropic bundle, and Lemma~\ref{lem:clifford-invariant}
proves invariance of $F$.
Proposition~\ref{prop:simultaneous-normalization} identifies
the normalized measure with the image of $F$ under the
common scalar-line isomorphism and complementary duality.
The intertwining identity \eqref{eq:lie-spin-intertwining}
therefore implies the asserted Ward identity on
${\matchcover^{\good}}$.

To extend the identity, take a smooth local superchart of ${\matchcover}$
and frames for its coefficient bundles. Expand the Ward expression
in monomials in its odd coordinates. Each coefficient is an
ordinary holomorphic function by Theorem~\ref{thm:regularity}.
Its restriction to the reduced good locus is zero, because we have
proved the full identity there.
For $r>0$ this reduced locus is dense, so the holomorphic identity
theorem makes each coefficient zero on the chart. Therefore the
Ward identity extends to ${\matchcover}$.
\end{proof}

\begin{corollary}[Ward identities at fixed puncture chiralities]\label{chiralities}
The projection of $\muhat$ onto any prescribed tuple of left and right
puncture chiralities is $\Spin(10)$-invariant. In particular, for
$\epsilon=0,1$ the two sections
\[
 \muhat^{[\epsilon]}=
 \sum_{\substack{0\leq q\leq10r\\ q\equiv s+\epsilon\ ({\rm mod}\ 2)}}
 i^{q-s}\bmu_q
\]
are separately invariant.
\end{corollary}
\begin{proof}
At each puncture the diagonal Lie algebra acts by sums of degree-zero
operators and operators that change exterior degree by two. Each
puncturewise parity projector therefore commutes with the action,
including on the conjugate right factors. Apply these projectors to
Theorem~\ref{thm:Ward}, then sum the resulting identities at fixed
total parity. Every linear combination of the two sections $\muhat^{[\epsilon]}$
satisfies the Ward identity. Their relative normalization in $\muhat$
comes from the determinant construction and \eqref{eq:phase-weight}.
\end{proof}

\begin{corollary}\label{cor:polarization}
The measure on supermoduli is independent of the auxiliary target
polarization $V$.
\end{corollary}

\begin{proof}
Fix the target quadratic space and its compatible
positive real form. The construction is functorial
under isometries of the polarized target space:
the constrained matter complexes, quotient
Grassmannians, determinant-line identifications,
and exterior tensors are transported by the
induced isomorphisms.

Consequently, for $g\in\operatorname{Spin}(10)$,
transporting the polarization from $V$ to $gV$
transports the resulting tensor by $g$, under
the corresponding identification of the spinor
coefficient bundles. Thus
\[
 \widehat\mu_{gV}=g\cdot\widehat\mu_V
                 =\widehat\mu_V,
\]
where the second equality follows from Theorem \ref{thm:Ward}
and connectedness of the spin group.
The compact spin group acts transitively on the
component of compatible polarizations under
consideration, proving the assertion.
\end{proof}

\section{The reduced formula and nonvanishing}
\label{sec:reduction}

We next identify the measure on the bosonic reduction. At a split
curve, the odd matter bundle $F_{L,\jv}$ from
\eqref{eq:F-sequence} is an elementary modification of
$L\otimes V$. Its cohomology is measured by evaluation of sections
of $L$ at the Ramond points. This gives a concrete expression for
the determinant, proves that suitable coefficients are nonzero,
and explains why only the balanced sector has a nonzero reduced
value.

In this section a point of the reduced paired base consists of two
pointed curves $C_L,C_R$, generalized spin  line bundles $L,L'$, and a
homology matching $\kappa$. Statements about one curve are written
with $C=C_L$; the analogous right formulas use $C_R,L'$ and
$\overline V$.

\subsection{Evaluation determinants} \label{evaluation}

At a good reduced point, $H^1(C,L)=0$ and Riemann--Roch gives
$h^0(C,L)=r$. Taking cohomology of \eqref{eq:F-sequence} therefore
gives the exact sequence
\[
\begin{split}
0\longrightarrow H^0(C,F_{L,\jv})
\longrightarrow H^0(C,L)\otimes V
\longrightarrow\bigoplus_iL_{p_i}\otimes Q_i\\
\longrightarrow H^1(C,F_{L,\jv})\longrightarrow0.
\end{split}
\]
Thus evaluation represents $R\Gamma(C,F_{L,\jv})$ by a
complex in degrees zero and one. For a balanced profile its
source and target have dimension $s=5r$:
\begin{equation}\label{eq:square-evaluation}
\ev_{L,\jv}:H^0(C,L)\otimes V
\longrightarrow\bigoplus_iL_{p_i}\otimes Q_i.
\end{equation}
The scalar version of this evaluation map occurs in \cite[(16) and proof of Prop. 7.4]{DO24}.

The determinant belongs to the inverse determinant-of-cohomology
line of the odd matter bundle:
\begin{equation}\label{eq:ev-line}
\det\left(\bigoplus_iL_{p_i}\otimes Q_i\right)
\otimes\det(H^0(C,L)\otimes V)^{-1}
\simeq(\det R\Gamma F_{L,\jv})^{-1}.
\end{equation}
This inverse is also the Berezinian contribution of the parity-
reversed complex $\Pi R\Gamma(C,F_{L,\jv})$.

Let $H_C$ denote the $g\times g$ matrix of the ordinary Hodge
pairing of the two reduced curves, using $\kappa$ and the period
normalization of Section~\ref{sec:normalization}. This notation
includes both curves and their matching. In compatible Hodge and
target determinant frames, the reduced section
$\widetilde s_{\jv,\kv}$ of \eqref{eq:h-A} is
\begin{equation}\label{eq:reduced-expression}
\frac{\det\ev_{L,\jv}\;
\overline{\det\ev_{L',\kv}}}{(\det H_C)^5}.
\end{equation}
The bar denotes the coefficient from the conjugate right family;
the spin line bundle $L'$ can be chosen independently of $L$.
The numerator contains the left line bundle in \eqref{eq:ev-line} and
its right analogue. The denominator is the contribution of the
cancelled even Hodge pairing, once for each of the five target
components. Together, including the restored constant factors,
they belong to $\Ber A_{\jv}\boxt\Ber A_{\kv}^c$.
The super Mumford identifications then place the measure in the
line bundle of \eqref{eq:pre-spin-coeff}. Thus
\eqref{eq:reduced-expression} is a two-sided line bundle-valued formula.
(For $g=0$ the Hodge matrix has size zero and determinant one.)

The formula is particularly useful for checking the constant term
in the odd-moduli expansion. At a bad reduced point, the
evaluation presentation fails, so we must use the
perfect complex $R\Gamma(C,F_{L,\jv})$ itself; 
its determinant section still has the meaning given
by Theorem~\ref{thm:regularity}.

\begin{proposition}\label{prop:reduced-support}
On the bosonic reduction, $\bmu_q=0$ for $q\ne s$.
The balanced reduced tensor also vanishes when either curve is
outside the good locus. Thus $\muhat$ and $\bmu_s$ have the same
bosonic reduction.
\end{proposition}

\begin{proof}
Write $F=F_{L,\jv}$ and $F'=F_{L',\kv}$ for the two odd
matter bundles. A square determinant is nonzero at a reduced
point exactly when the corresponding map is an isomorphism.
For the residual odd presentation of $\mathscr C_{\jv,\kv}$,
this is equivalent to vanishing of its two cohomology groups.
The exact sequences \eqref{eq:C-cohom0}--\eqref{eq:C-cohom1}
then force $H^0(F),H^1(F),H^0(F'),H^1(F')$ all to vanish.
In particular their Euler characteristics are zero, so
\eqref{eq:F-Euler} gives $q=s$.

For $q=s$, the defining exact sequence \eqref{eq:F-sequence} 
of the odd matter bundle gives
$H^1(F)\twoheadrightarrow H^1(L)\otimes V$. If $H^1(L)$ is
nonzero, then $h^1(F)=h^0(F)>0$, and the determinant vanishes.
The same argument applies on the right. Finally the phase weight
of the balanced sector is one, proving the assertion about
$\muhat$ and $\bmu_s$.
\end{proof}

For the Ramond ground states, fixing the GSO chirality on each side
selects uniform degree parity on that side. Since there are $2r$
punctures, either uniform choice gives even total degree $q$. Hence
the selected components lie in $\muhat^{[r\bmod 2]}$. For odd $r$
the balanced degree $5r$ is odd: every uniform-chirality component
vanishes on the bosonic reduction by Proposition~\ref{prop:reduced-support},
and in genus zero it vanishes on the full superbase 
by an observation in Section~\ref{sec:low-genus}.
Equivalently, a generator of the center of $\Spin(10)$ acts on
$2r$ identical-chirality spinors by $(\pm i)^{2r}=(-1)^r$.
The reduced tensor is separately invariant on each side.
In the two-Ramond model of Section~\ref{sec:quartic}, a linear term in
the mixed parameter $t$ is the first possible contribution in the other
charge-parity class.

To produce a nonzero coefficient, we choose $r$ Ramond evaluations that
distinguish all sections of $L$. At each of those points impose
the full rank-five quotient of the polarization. This gives an explicit
balanced profile with an invertible evaluation map.

\begin{proposition}\label{prop:nonempty}
If $H^1(L)=0$, there are balanced quotient data for which the
odd matter bundle $F_{L,\jv}$ is acyclic. In particular, the
reduced tensor is nonzero at suitable points of the good locus.
For $r=0$ the quotient data are empty and
$F_{L,\varnothing}=L\otimes V$ is acyclic whenever $H^1(L)=0$.
\end{proposition}

\begin{proof}
The kernel of residue evaluation
$H^0(L)\to\bigoplus_iL_{p_i}$ is $H^0(L(-D))$, which is
zero by \eqref{eq:good-duality}. Its source has dimension $r$.
Choose $r$ rows forming an invertible minor. At those punctures
set $Q_i=V$; at every other puncture set $Q_i=0$.
The total charge is $5r$, and \eqref{eq:square-evaluation} is
an isomorphism. Its cohomology sequence gives the 
acyclicity. Apply the construction separately to each member of a
good pair. When $r=0$, both cohomology groups of $L$ vanish and
the same argument uses the empty evaluation matrix.
\end{proof}

Here is what happens for low-genus. When $g=0$, $L$ is
$\OO_{\mathbb P^1}(r-1)$  so all reduced points
are good, for all $r \geq 0$. When $g=1$ and $r>0$, the positive
degree of $L$ again gives $H^1(L)=0$. For $g=1,r=0$, the three
nontrivial two-torsion theta characteristics are good, while the
trivial theta characteristic is odd and has a section.
For $g=2,r=1$, one obtains good points by choosing
$D\not\sim K_C$: a nonzero section of the degree-zero line bundle
$K_CL^{-1}$ would give $L=K_C$ and hence $D\sim K_C$.

\subsection{The reduced invariant}

The reduced expression has a direct geometric interpretation.
Let $E_L=\EE_L|_t=\bigoplus_iL_{p_i}$ denote the left residue
space at the reduced point, and let $K_L\subset E_L$ be the
image of $H^0(C_L,L)$ under evaluation.
For two sections of $L$, their product is a meromorphic
one-form with at most simple poles at the points of $D$.
The sum of its residues is zero, which says $q_L|_{K_L}=0$.
Since evaluation is injective of rank $r$, this makes $K_L$
maximal isotropic in the rank-$2r$ residue space.

The top exterior power of evaluation tensored with $V$ gives
\begin{equation}\label{eq:F-reduced}
F_L\in
(\det H^0(L))^{-5}\otimes\Delta_V^{-r}
\otimes\bigwedge^{5r}(E_L\otimes V).
\end{equation}
Its component with degree $j_i$ in $L_{p_i}\otimes V$ is
exactly the coefficient of the quotient evaluation determinant.
Lemma~\ref{lem:clifford-invariant}, with $d=r$ and target $V$,
proves its separate spacetime spin invariance.
The right tensor $F_R$ has the analogous description.
On the reduction, the combined bundle is $K_L\oplus K_R$,
so the full measure consists of these two tensors multiplied
by the Hodge factor in \eqref{eq:reduced-expression}.

This residue-theorem argument explains invariance at reduced
points. The mixed ordinary-period/Ramond-residue
corrections are illustrated explicitly by \eqref{eq:Kt} below,
demonstrating the need for our full construction.

\section{Failure of the balanced projection}
\label{sec:quartic}

On the bosonic reduction, Proposition~\ref{prop:reduced-support}
shows that only the balanced component survives. The purpose of this
example is to distinguish that fact from invariance of the balanced
component over the full superbase. We first compute a Ward expression
for a two-dimensional isotropic residue bundle. We then realize its
parameters by deformations of actual genus-two supercurves. The
calculation identifies a nonzero quartic term which the full
completion cancels using neighboring charge sectors.

\subsection{Two Ramond punctures}

Set $r=1$. The two residue bundles have rank two, so locally choose
hyperbolic bases
\[
\EE_L=\langle e,f\rangle,\qquad
\EE_R=\langle e',f'\rangle,\qquad
q_L(e,f)=q_R(e',f')=1,
\]
with $q_L(e,e)=q_L(f,f)=q_R(e',e')=q_R(f',f')=0$.
These are local quadratic-space bases; they can mix the two
puncture residue line bundles. Such orthogonal changes preserve the
diagonal spacetime action and the total exterior degree on each
side.

Use the normalized residue maps of \eqref{eq:right-phase}.
Choose a local flat symplectic frame of the matched
ordinary cohomology bundle. For $a=L,R$, let
$a_a:\mathscr Z_a\to\mathcal O_T^g$ be the ordinary
$A$-period map. Its reduction on $H^0(C_a,K_{C_a})$
is an isomorphism, so $a_a$ is locally surjective.
Choose a splitting
\[
\mathscr Z_a=S_a\oplus N_a,\qquad
N_a=\ker a_a,\qquad a_a|_{S_a}=\mathrm{id}.
\]
For $r=1$, the ranks are $g|0$ and $0|1$,
respectively. The bilinear identity implies that
the Ramond residues of $N_a$ span an isotropic
line in $\mathcal E_a$.
Choose its generator to have residue $e_a$, where
$(e_L,f_L)=(e,f)$ and $(e_R,f_R)=(e',f')$.
Adding a multiple of this generator to each $A$-normalized form
makes the mixed residue block take values in the complementary
line spanned by $f_a$. The bilinear identity then gives
\begin{equation}\label{eq:r1-periods}
p_a(u_a,\nu_a)
=\binom{u_a}{\Omega_au_a+\Beta_a\nu_a},
\qquad
w_a(u_a,\nu_a)=f_a\Beta_a^t u_a+e_a\nu_a.
\end{equation}
Here $u_a$ is the column of coefficients in $S_a$,
$\nu_a$ is the coefficient in $N_a$, and $\Beta_a$ is an
odd column of length $g$. The pairing of two $S_a$ residues is
zero, since both lie along $f_a$, so the ordinary bilinear
relation makes $\Omega_a$ symmetric. The mixed relation fixes
the coefficient $\Beta_a^t$ in the residue formula. Superscript
$t$ in these matrices denotes transpose, with odd entries kept in
the displayed order.

Introduce the period difference $\Delta$ and the even (nilpotent) scalar $t$ by
\begin{equation}\label{eq:t}
\Delta=\Omega_L-\Omega_R,
\qquad t=\Beta_L^t\Delta^{-1}\Beta_R.
\end{equation}
Both $\Delta$ and $\Delta^{-1}$ are symmetric, and $\Delta$ is
invertible because its reduction is the Hodge comparison on
${\matchcover}$. The right odd period is expressed in the phase-adjusted
basis. More explicitly, if a raw generator has residue $e'$, then
multiplying it by $-i$ makes its residue for $w_R=i w_R^{\rm raw}$
again equal to $e'$. With this fixed residue basis,
$\Beta_R^{\rm norm}=-i\Beta_R^{\rm raw}$, hence
$t_{\rm norm}=-i t_{\rm raw}$. 

Matching the $A$-periods identifies $u_L=u_R=u$. Matching the
$B$-periods then gives
\[
 u=\Delta^{-1}(\Beta_R\nu_R-\Beta_L\nu_L).
\]
For either side,
$\Beta_a^t\Delta^{-1}\Beta_a=0$: the symmetric coefficients
cancel in pairs when multiplied by anticommuting odd entries.
For the cross terms,
$\Beta_R^t\Delta^{-1}\Beta_L=-\Beta_L^t\Delta^{-1}\Beta_R=-t$.
Substituting into the two residue formulas therefore gives
\begin{equation}\label{eq:Kt}
K_t=\operatorname{span}\{e+t f',\ e'+t f\}.
\end{equation}
Its two generators have zero self-pairing, and their mutual pairing
for $q_L-q_R$ is $t-t=0$. This is the bundle $K$ of
Proposition~\ref{prop:K} in explicit coordinates.

\subsection{The exterior tensor and its balanced component}

Let $v_1,\ldots,v_5$ be a basis of $W=\overline V$, and write
\[
x_a=e\otimes v_a,\quad y_a=f\otimes v_a,\quad
z_a=e'\otimes v_a,\quad w_a=f'\otimes v_a.
\]
The letters $x_a,y_a,z_a,w_a$ in this calculation denote
exterior vectors in the indicated coefficient spaces.
In local frames for the scalar line bundle factors, the exterior tensor
of $K_t\otimes W$ is
\begin{equation}\label{eq:Xit}
F_t=\bigwedge_{a=1}^5(x_a+t w_a)
\wedge\bigwedge_{a=1}^5(z_a+t y_a).
\end{equation}
Before the left exterior duality, a charge-$q$ component has left
and right exterior degrees $(10-q,q)$. Thus the balanced
component $q=5$ is $F_t^{(5,5)}$. 

For the target bivector involving $v_1,v_2$, the two creation
operators are exterior multiplication by
\begin{equation}\label{eq:CLCR}
C_L=x_1\wedge y_2+y_1\wedge x_2,
\qquad C_R=z_1\wedge w_2+w_1\wedge z_2.
\end{equation}
The difference form gives the full Ward identity
\begin{equation}\label{eq:full-exterior-Ward}
(C_L-C_R)\wedge F_t=0.
\end{equation}
This is Lemma~\ref{lem:clifford-invariant} applied to $K_t$.
We will see what happens when it is applied only to the
$(5,5)$ component.

Order the exterior basis as
\[
x_1,\ldots,x_5,\ y_1,\ldots,y_5,\
z_1,\ldots,z_5,\ w_1,\ldots,w_5.
\]
In $C_L\wedge F_t^{(5,5)}$, the coefficient of
\begin{equation}\label{eq:witness-monomial}
x_1\wedge\cdots\wedge x_5
\wedge y_1\wedge y_2
\wedge z_2\wedge\cdots\wedge z_5\wedge w_1
\end{equation}
is $t^2$.
To obtain it, choose $t w_1$ in place of $x_1$ and $t y_1$ in
place of $z_1$ in \eqref{eq:Xit}, then wedge with
$x_1\wedge y_2$. The resulting permutation to the prescribed
order has positive sign. This is the only contribution: the other
term $y_1\wedge x_2$ in $C_L$ would require choosing $t y_2$
in place of $z_2$, whereas the witness contains $z_2$.

The monomial in \eqref{eq:witness-monomial} has exterior bidegree $(7,5)$. The term
$C_R\wedge F_t^{(5,5)}$ has bidegree $(5,7)$, so the nonzero coefficient 
$t^2$ cannot be canceled within the balanced sector.
In the full identity \eqref{eq:full-exterior-Ward},
it is cancelled by $C_R$ acting on $F_t^{(7,3)}$.
The analogous cancellation in degree $(5,7)$ uses
$F_t^{(3,7)}$. These are the neighboring equal-charge sectors
$q=3$ and $q=7$ whose inclusion accounts for the quartic terms.

A physical motivation for the mixed parameter
$\Beta_L^t\Delta^{-1}\Beta_R$ is the contraction of a left and a
right gravitino insertion through the ordinary bosonic zero modes.
Such a contraction couples a left and a right matter fermion and can
transfer charge between chiral factors. With a single chiral residue
system, the top exterior degree would instead fix the total degree
to $5r$. A comparison with worldsheet contractions, including their
normalizations, is a question for the vertex-operator construction.

\subsection{Realization on a family of supercurves}

It remains to show that $t^2$ is nonzero on an
actual family of supercurves. Take a good reduced
point with $g=2$, $r=1$, and $n=0$.
Then $h^0(L)=1$.

We first describe the infinitesimal variation
of the odd ordinary periods. At a split curve,
the odd tangent space is $H^1(C,L^{-1})$,
while the odd closed forms are parametrized
by $H^0(C,L)$. The first-order variation
of their ordinary cohomology classes is,
up to a fixed nonzero normalization,
the cup product
\[
H^1(C,L^{-1})\otimes H^0(C,L)
\longrightarrow H^1(C,\mathcal O_C).
\]
By Serre duality, its dual is the multiplication map
\begin{equation}\label{eq:Beta-dual}
H^0(C,K_C)\otimes H^0(C,L)
\longrightarrow H^0(C,K_C\otimes L).
\end{equation}
This identification of the cup product with
the odd-period variation also follows from
the first-order formula of
\cite[Section~3.7, equation~(3.46)]{DP15}.

To relate this to Section 10.1, recall that
$\Beta_a=(\Beta_{a,1},\Beta_{a,2})^t$
is the column of ordinary $B$-periods of
the normalized odd form on side $a=L,R$.
Let $s_a\in H^0(C_a,L_a)$ be the unique section
whose Ramond residue is $e_a$, with the right-hand
residue understood in the normalized convention
of (4.14).
For an odd deformation
$\delta\chi_a\in H^1(C_a,L_a^{-1})$,
the preceding cup-product description gives
\begin{equation}\label{eq:Beta-variation}
\delta\Beta_{a,I}
=c_a\langle\delta\chi_a,\omega_{a,I}s_a\rangle,
\qquad I=1,2,
\end{equation}
where $c_a\ne0$ depends on the period
and generator normalizations.

Since $s_a$ is nonzero, multiplication by $s_a$
is injective on $H^0(C_a,K_{C_a})$.
Thus the differential of the odd-period map
has rank two on each side.

Choose such directions separately on the left and right, with
coordinates $\zeta_1,\zeta_2$ and $\eta_1,\eta_2$. Absorb the
nonzero normalization into them so that to first order
\[
 \Beta_L=\binom{\zeta_1}{\zeta_2},\qquad
 \Beta_R=\binom{\eta_1}{\eta_2}.
\]
Smooth local supermoduli charts let us restrict to these directions,
setting the remaining odd coordinates to zero and fixing the reduced
even parameters. 

Since there are just two odd generators on each
side, each one-sided odd period has only its linear
term on this slice. Nilpotent even corrections to $\Delta^{-1}$ contribute
only degrees higher than four to $t^2$. 
Let $\Delta_0$ denote the reduction of $\Delta=\Omega_L-\Omega_R$ 
at the chosen bosonic point. Since $t$ begins in odd-moduli degree two, 
only $\Delta_0^{-1}$ contributes to the quartic term of $t^2$.
We find:
\begin{equation}\label{eq:quartic-nonzero}
t^2=-2\det(\Delta_0^{-1})\,
\zeta_1\zeta_2\eta_1\eta_2\ne0.
\end{equation}
Indeed, the products of the two diagonal entries of
$\Delta_0^{-1}$ give coefficient $-2$, and the two off-diagonal
entries give coefficient $+2$, in the order of odd generators
shown. This is the determinant in \eqref{eq:quartic-nonzero}.

The scalar determinant and Mumford line bundle identifications are
isomorphisms in the chosen local frames, so their common factor is
a unit. Multiplying by this unit preserves the nonzero
leading quartic coefficient. The period calculation therefore
proves the asserted failure for the line bundle-valued measure itself,
and establishes Proposition~\ref{prop:counter-intro}.

\begin{remark}
To remain in exterior bidegree $(5,5)$ in \eqref{eq:Xit}, a
replacement from left to right must be accompanied by one from
right to left. The first correction is therefore proportional
to $t^2$. Since the leading term of $t$ has odd-moduli bidegree
$(1,1)$, this correction has bidegree $(2,2)$ and total degree
four. This explains why the balanced projection passes a
quadratic test but fails the quartic one.
\end{remark}

\section{Some special cases}
\label{sec:low-genus}

The general construction has useful specializations at $r=0$
and in low genus. They also separate the roles of ordinary periods,
Ramond residues, and NS markings. We describe these cases using
the stable moduli space from \eqref{eq:stable-range}; when a
forgetful map is available, it provides an additional way to
interpret the same construction.

\subsection{The case of no Ramond punctures}
\label{sec:no-Ramond}

Let $r=0$ and $2g-2+n>0$. Each profile is empty, its charge is
zero, and all residue and quotient bundles have rank zero.
The constrained matter sheaf and constrained matter complex become
\[
 \W_{\varnothing}=\OO_{\X}\otimes V,\qquad
 A_{\varnothing}=R\pi_*\OO_{\X}\otimes V.
\]
On the reduction, $L^2\simeq K_C$ and the odd matter bundle is
\[
 F_{L,\varnothing}=L\otimes V,\qquad
 \chi(F_{L,\varnothing})=5\chi(L)=0.
\]
Thus the ranks in the regularity proof agree automatically. The
paired cone $\mathscr C_{\varnothing,\varnothing}$ has its
regular determinant section by Theorem~\ref{thm:regularity}.
There are no Ramond spinor factors, so the coefficient is scalar
and the spacetime Ward identity is automatic. The NS inverse
insertion lines are still there, and are evaluated against insertions, 
as discussed in Section \ref{sec:physical}.

On a component where both theta characteristics are even, the
paired good locus is dense. There $\Lambda_L$ and $\Lambda_R$
are even bundles concentrated in degree zero, and their dual 
topological comparison maps give the unramified superperiod 
pairing. On the bosonic reduction this is the ordinary Hodge 
pairing. The inverse determinant of this pairing already includes the
five target components. Equivalently, in compatible frames it is
the fifth power of the inverse determinant for a one-dimensional
target. Applying the super Mumford identification gives the
source-free scalar construction. For $g\geq 2$, with
compatible fixed normalizations of the period pairing
and the Mumford isomorphism, this recovers the measure
of \cite[Section~2.2, Theorem~2.1]{FKP24},
pulled back under the forgetful map when $n>0$.

The NS markings contribute
the lines in \eqref{eq:NS-lines}; the low-genus cases are covered
by the same direct paired-cone construction.

On a component with an odd theta characteristic on either side,
that spin line bundle has $h^0(L)>0$ at every reduced point and the
paired good locus is empty. Theorem~\ref{thm:regularity} still
constructs the section directly on the whole component. Its
restriction to the bosonic reduction is zero by
Proposition~\ref{prop:reduced-support}, since
$h^0(L)=h^1(L)>0$.

A joint work in preparation, with M. Corrêa and S. Noja, strengthens 
this conclusion by proving vanishing to order at least $10$ in the total 
odd ideal when one spin structure is odd, and at least $20$ when both are odd.

\subsection{Low genus and forgetting NS punctures}

The numerical input is uniform in the genus:
\[
 \deg L=g-1+r,\qquad \chi(L)=r,\qquad
 \chi(F_{L,\jv})=5r-J(\jv).
\]
These identities are those of \eqref{eq:split-structure} and
\eqref{eq:F-Euler}. Together with the stability condition, they
explain the following cases.

For $g=0$, $L\simeq\OO_{\mathbb P^1}(r-1)$ and every
reduced point is good. The ordinary cohomology bundle $\HH$
vanishes. Period matching therefore leaves the direct sum of the
two chiral residue images, each of rank $r$ on the full superbase. For $r>0$ their
top exterior tensors each have degree $5r$, so after left
exterior duality only the balanced component occurs. For $r=0$
the residue spaces are zero and there is a single scalar component.
Thus the genus-zero completion has only the balanced term, including
all odd-moduli coefficients.
In the pure Ramond case ($n=0$, $2r\geq4$), Ott and Voronov give an
explicit quotient description of the genus-zero supermoduli space
\cite{OV23}.

For $g=1$ and $r>0$, positivity of $\deg L=r$ makes every
reduced point good, but $\HH$ has rank two. Therefore
ordinary periods can couple the chiral residues. With $r=1$,
there is one odd $B$-period on each side. In the local normal
form of Section \ref{sec:quartic}, write the scalar even periods as
$\tau_L,\tau_R$ and the odd ones as $\beta_L,\beta_R$.
Then
\[
 t=\frac{\beta_L\beta_R}{\tau_L-\tau_R},\qquad t^2=0
\]
in the fixed period normalization, because each odd scalar squares
to zero. The exterior bidegree-$(5,5)$ term in \eqref{eq:Xit}
is its constant term and is separately invariant. Terms linear
in $t$ have exterior bidegrees $(6,4)$ and $(4,6)$; before
left duality these are the equal-charge sectors $q=4$ and $q=6$.
They illustrate the additional components in the normalized
completion. The quartic obstruction in genus two uses two
independent odd periods on each side.

For $g=1,r=0$, a nontrivial two-torsion spin line bundle has no
cohomology, while the trivial line bundle is the odd theta characteristic.
The good-locus description applies to pairs of nontrivial spin
line bundles; the regularity construction of Theorem 5.5 also applies to 
pairs containing a trivial spin line, even though their paired good locus is empty.

Finally consider the NS markings. If $2g-2+2r>0$, forgetting
them leaves a stable marked curve and gives
\[
 f:\M_{g,n,2r}\longrightarrow\M_{g,0,2r}.
\]
The universal curve and its Ramond structure on the source are
pullbacks from this target. The same holds for the constrained
matter complexes $A_{\jv}$, their constant-function and period
maps, and the Ramond sign line bundles. The punctured Mumford formula
then gives
\[
 K_{\M_{g,n,2r}}\otimes\PP_{\mathrm{NS}}^{-1}
 \simeq f^*K_{\M_{g,0,2r}}.
\]
Thus the NS line bundle factors express the extra marked directions in
the canonical line bundle.
On the induced matching covers, 
the equality of source-free sections,
under these canonical line identifications, is
\[
 \muhat_{g,n,2r}=(f_L\times f_R^c)^*\muhat_{g,0,2r},
 \qquad 2g-2+2r>0.
\]
Here $f_L,f_R$ forget the NS labels of their respective sides.
Even when these sets differ, the maps preserve the compact curves
and hence induce the stated map of matching covers. The construction made directly on
$\M_{g,n,2r}$ also covers the stable cases with unstable
forgetful target: $g=0,r=1,n\geq1$;
$g=0,r=0,n\geq3$; and $g=1,r=0,n\geq1$.
In each case, abstract NS coefficients enter the evaluation of
Section \ref{sec:physical} through $\PP_{\mathrm{NS}}$.

\section{Physical interpretation and scope}
\label{sec:physical}

We have constructed the holomorphic tensor $\muhat$ on the
homology-matching cover $\matchcover$.
For any holomorphic section $\mathcal V_{\ext}$ of
$\mathscr E_{\ext}$, contraction gives a scalar
Berezinian measure
$\langle\muhat,\mathcal V_{\ext}\rangle
\in\Gamma({\matchcover},K_{\M}\boxt K_{\M^c})$;
this algebraic evaluation does not require
identifying $\mathcal V_{\ext}$ with a physical
vertex operator. This separates the geometric construction of the measure
from the choice of physical external states.

Ramond punctures lead to spacetime
spinor coefficients. The basic Ramond spin fields occur in
\cite[Section~5.4 and Appendix~C]{Witten13}. In their absence the coefficient is scalar.
The NS line bundles appear intrinsically in the punctured super Mumford
formula. The genus-zero NS construction of
\cite[Section~5 and Theorem~1]{CGV24} relates the NS lines to
correlators.   

Before a choice of external Ramond states, the geometric tensor contains
both half-spin representations at every Ramond puncture. A GSO choice
selects one chirality at all Ramond insertions on each chiral side;
see \cite[Section~5.4]{Witten13}. In the compact conjugate-right
convention of Section~\ref{spin}, equal left and right degree parities
correspond to opposite diagonal half-spin representations, and opposite
parities correspond to equal ones. These are the opposite- and same-chirality
choices, respectively, when translating to the usual IIA and IIB
assignments. The sign lines record the associated changes of Ramond
frames; the choice of external states is additional data.

The super Mumford isomorphism supplies the geometric measure factor.
To obtain a physical amplitude one must specify external states and
their matter insertions, including their momentum dependence, and
compare the resulting correlator with the geometric pairing above.
For example, the massless NS--NS matter insertion carries a
polarization tensor and has chiral weights $(\tfrac12,\tfrac12)$.
Its vector indices belong to the external state, and fermion
insertions can absorb zero modes. For an unintegrated Ramond ground
state in the conventional picture $-\tfrac12$, the matter spin field
has weight $5/8$; the superghost exponential and the $c$ ghost have
weights $3/8$ and $-1$, respectively. The sum is zero, consistent
with the absence of an additional Ramond conformal-weight line in
\eqref{eq:SM}. Comparing the geometric coefficients with normalized
vertex-operator correlators, including their phases, is the subject
of the sequel.

At a mixed label the Ramond side supplies a spinor coefficient and the
NS side an inverse insertion line. The physical NS matter operator
depends on the external state \cite{WitPert}. The homology matching
in the geometric tensor is the same for all four assignments of types.
Section~\ref{sec:unequal} gives the charge condition when the numbers
of Ramond insertions differ.

Regularity here means holomorphicity on the matching cover of the
moduli of smooth punctured supercurves, including the cohomology-jumping
loci. Factorization and integrability at the compactification boundary
require an analysis of degenerating families. In particular, Ramond
sewing involves an odd gluing parameter \cite[Section~5.4]{Witten13}.

\section{Unequal numbers of Ramond punctures}\label{sec:unequal}

Fix an ordered set $I$ of labels with $2g-2+|I|>0$. On side
$a=L,R$, let $R_a\subset I$ be the set of Ramond labels,
$|R_a|=2r_a$, and put $N_a=I\setminus R_a$. Write $\M_a$ for
the corresponding chiral moduli space and $\matchcover$ for the
homology-matching cover of $\M_L\times\M_R^c$ as in
Section~\ref{sec:neighborhood}. At label $i$, the left factor of
$\mathscr E_{\ext}^{\vee}$ is $\scrS_{L,i}$ for $i\in R_L$ and
$\mathcal L_{L,i}^{-1}$ for $i\in N_L$, where $\mathcal L_{L,i}$
is the NS insertion line of \eqref{eq:NS-lines}. The right factors
are the conjugates of the analogous factors indexed by $R_R$ and
$N_R$. We use the ordering of Section~\ref{order}.

Put $j=J(\jv)$ and $k=J(\kv)$ for profiles on $R_L$ and $R_R$.
The charge condition and the normalization of the sum become
\begin{equation}\label{eq:unequal-sum}
 j-5r_L=k-5r_R=d,\qquad
 \widehat\mu^{[\epsilon]}=
 \sum_{\substack{\jv,\kv,d\\J(\jv)-5r_L=J(\kv)-5r_R=d\\ d\equiv\epsilon\pmod 2}}
 i^d\,\bmu_{\jv,\kv}.
\end{equation}
The sum runs over profiles, including the empty profile on a side
with no Ramond punctures. Its range satisfies
$|d|\leq 5\min(r_L,r_R)$. In particular, if only one side has
Ramond punctures, only its balanced charge occurs.

\begin{proposition}\label{prop:unequal}
The coefficients in \eqref{eq:unequal-sum} are holomorphic on the
entire matching cover. Each of the two sums is $\Spin(10)$-invariant
on every component with dense joint good locus. This includes all
components when $r_L,r_R>0$, and the even-spin component on an
unramified side when just one of $r_L,r_R$ is zero.
\end{proposition}

\begin{proof}
The reduced odd matter bundles of \eqref{eq:F-sequence} have Euler
characteristics $5r_L-j$ and $5r_R-k$. The matching of ordinary
cohomology still cancels the even Hodge blocks. By
\eqref{eq:C-cohom0} and \eqref{eq:C-cohom1}, the difference of the
two residual odd ranks is $(5r_R-k)-(5r_L-j)$. Thus
\eqref{eq:unequal-sum} is precisely the condition for the remaining
differential to be square. Local cancellation and its determinant
section give regularity on the full cover as in
Theorem~\ref{thm:regularity}. The chiral line bundle calculations apply
separately. On the left, \eqref{eq:A-line} and \eqref{eq:R-to-T}
give the target character
$\Delta_V^{1-g-r_L}\Delta_V^{r_L}=\Delta_V^{1-g}$,
and on the right they give its conjugate. Restoring the constants
and applying the punctured Mumford isomorphism and
Lemma~\ref{lem:plucker} gives the coefficients in
$(K_{\M_L}\boxt K_{\M_R^c})\otimes\mathscr E_{\ext}^{\vee}$.

On the joint good locus put $h=r_L+r_R$. The ordinary periods map
$\scrZ_L\oplus\scrZ_R\to\HH$ has invertible even block and kernel
of rank $0|h$. The residues embed this kernel after parity reversal:
on the reduction the kernel of either chiral evaluation is
$H^0(C_a,L_a(-D_{R,a}))\simeq H^1(C_a,L_a)^\vee=0$. The bilinear
relations in Proposition~\ref{prop:K} give an isotropic image
$K_{\rm raw}\subset\EE_L\oplus\EE_R$ of rank $h$, half the ambient
rank. We use the right residue convention of Section~\ref{sec:normalization}
and put $K=(1\oplus i)K_{\rm raw}$ as in Section~\ref{comparison}.

Write $W=\overline V$, $X_a=\EE_a\otimes W$,
$A=K_{\rm raw}\otimes W$, $m=5h$ and $u=\dim X_L=10r_L$.
The component of $\det A\to\bigwedge^m(X_L\oplus X_R)$
tested by the two quotient profiles has exterior bidegree $(u-j,k)$:
one projects to $X_L/I_{\jv}$ on the left, where $I_{\jv}$ is
the embedded dual quotient of rank $j$, and to the rank-$k$ residue
quotient on the right. The minor is square exactly when $u-j+k=m$.
Complementary duality \eqref{eq:global-complementary-duality} then
gives puncture degrees $(j,k)$.

For clarity, the determinant comparison of Section~\ref{comparison}
also works when the two quotient ranks differ. Its block eliminations
remove the ordinary matching isomorphism and the chiral period
sequences separately. They give the extended complex
\eqref{eq:extended-residue-complex}, with source ranks $(m,j)$
and target ranks $(u,k)$. The zero profiles fix its common
determinant \emph{line} even when the zero-profile differential is
rectangular. In the ordered frames of that section, eliminating the
$-1_j$ pivot contributes $(-1)^{mj+j}$. Passing from the target-first
determinant frame $x\otimes v\otimes p\otimes a^{-1}$ to
$a^{-1}\otimes x\otimes p\otimes v$ contributes
$(-1)^{m(u+k+j)+jk}$. Here $a,x,p,v$ have ranks $m,u,j,k$,
respectively. Since $m+j=u+k$ and $u$ is even, the product is
$(-1)^m$, independent of the profiles. This sign enters the single
comparison of scalar lines. Right rephasing multiplies the minor by
$i^k$, and the common factor $i^{-5r_R}$ gives the weight $i^d$.

There is one further determinant character when the counts differ.
Complementary duality leaves the line
\[
 \det A^{-1}\otimes\det X_L
 =(\det K_{\rm raw})^{-5}\otimes(\det\EE_L)^5
     \otimes(\det W)^{r_L-r_R}.
\]
The last factor supplies precisely the product of the left and conjugate
right half-determinants in the puncture spinors, since $\det W\simeq
(\det V)^{-1}$. The remaining geometric line has trivial spacetime action.

Lemma~\ref{lem:clifford-invariant} now applies with half-rank
$h$. To see the target character under complementary duality,
take $B\in\mathfrak{gl}(V)$. The Fock trace correction is
$h\operatorname{Tr}B$ and the left determinant contributes
$-2r_L\operatorname{Tr}B$. Their sum
$(r_R-r_L)\operatorname{Tr}B$ is exactly the character of the
$2r_L$ left and $2r_R$ conjugate right half-determinant factors.
The creation and contraction identities
\eqref{eq:complement-generator-identities} hold factor by factor;
the intertwiner on exterior degree $n$ is $i^{m-n}\mathcal D$,
which equals $\mathcal D$ on the top tensor of $K\otimes W$.
This proves the Ward identity there. The puncture parity projectors
commute with the action, and $d\bmod 2$ is determined by the right
puncture parities. Both sums therefore satisfy the identity on the
joint good locus. Coefficientwise holomorphic continuation as in
Theorem~\ref{thm:Ward} proves it on each component specified above.
\end{proof}

If one side has no Ramond divisors and has odd spin, and the other
has Ramond divisors, the joint good locus is empty. The regular
coefficient construction above still applies; the Ward identity on
that component remains open here. When both sides have no Ramond
divisors, the measure is scalar and Theorem~\ref{thm:main} applies
on every spin component.


\begin{thebibliography}{FKP24}

\bibitem[CGV24]{CGV24}
Sergio Luigi Cacciatori, Samuel Grushevsky, and Alexander A. Voronov,
\emph{Tree-Level Superstring Amplitudes: The Neveu--Schwarz Sector},
arXiv:2403.09600 (2024), especially Section~5 and Theorem~1.
\href{https://arxiv.org/abs/2403.09600}{arXiv:2403.09600}.

\bibitem[Di19]{Di19}
 D. J. Diroff, \emph{The Super Mumford Form in the Presence of Ramond and Neveu-Schwarz Punctures},
arXiv:1907.07256.

\bibitem[DO23]{DO23}
Ron Donagi and Nadia Ott,
\emph{The bad locus in the moduli of super Riemann surfaces with Ramond punctures},
J. Geom. Phys. (2023), article~104765.
\href{https://arxiv.org/abs/2208.02478}{arXiv:2208.02478}.

\bibitem[DO24]{DO24}
Ron Donagi and Nadia Ott,
\emph{A measure on the moduli space of super Riemann surfaces with Ramond punctures},
arXiv:2410.12912 (2024). Section, theorem, and equation numbers refer to
\href{https://arxiv.org/abs/2410.12912v2}{version~2 (2026)}.

\bibitem[DP15]{DP15}
Eric D'Hoker and D. H. Phong,
\emph{The Super Period Matrix with Ramond Punctures in the
supergravity formulation},
arXiv:1501.02675 (2015),  Section~3.7 and equation~(3.46).
\href{https://arxiv.org/abs/1501.02675}{arXiv:1501.02675}.

\bibitem[FKP20]{FKP20}
Giovanni Felder, David Kazhdan, and Alexander Polishchuk,
\emph{The moduli space of stable supercurves and its canonical line bundle},
arXiv:2006.13271 (2020), version~3 (2023), Theorem~B and Section~8.4.
\href{https://arxiv.org/abs/2006.13271}{arXiv:2006.13271}.

\bibitem[FKP24]{FKP24}
Giovanni Felder, David Kazhdan, and Alexander Polishchuk,
\emph{Superperiods and superstring measure near the boundary of the
moduli space of supercurves},
arXiv:2408.11136 (2024),  Section~2.2.
\href{https://arxiv.org/abs/2408.11136}{arXiv:2408.11136}.


\bibitem[FH91]{FH91}
W. Fulton and J. Harris,
\textit{Representation Theory: A First Course},
Graduate Texts in Mathematics, vol.~129,
Springer-Verlag, New York, 1991.

\bibitem[H89]{H89}
R. Howe,
\emph{Remarks on classical invariant theory},
\textit{Trans. Amer. Math. Soc.} \textbf{313} (1989),
no.~2, 539--570.
doi:10.1090/S0002-9947-1989-0986027-X.

\bibitem[N20]{N20}
K. Neerg{\aa}rd,
\emph{Fock space dualities},
\textit{J. Math. Phys.} \textbf{61} (2020),
no.~8, 081702.
doi:10.1063/5.0015578.
\href{https://arxiv.org/abs/2005.13843 }{arXiv:2005.13843}.

\bibitem[OV23]{OV23}
Nadia Ott and Alexander A. Voronov,
\emph{The supermoduli space of genus zero super Riemann surfaces with Ramond punctures},
J. Geom. Phys. (2023), article~104726.
\href{https://doi.org/10.1016/j.geomphys.2022.104726}{doi:10.1016/j.geomphys.2022.104726}.

\bibitem[RSV89]{RSV89}
A. A. Rosly, A. S. Schwarz, A. A. Voronov, \emph{Superconformal Geometry and String Theory}, 
Comm. Math. Phys. 120 (1989), 437–450.

\bibitem[V88]{V88}
A. A. Voronov, \emph{A formula for the Mumford measure in superstring theory}, 
Funct. Anal. Appl. 22 (1988), no.2, 139–140.

\bibitem[Wey03]{Wey03}
Jerzy Weyman, \emph{Cohomology of Vector Bundles and Syzygies}, 
Cambridge Tracts in Mathematics 149, Cambridge University Press, 2003, §4.1 (Borel–Weil–Bott).

\bibitem[Wit12]{WitPert}
Edward Witten, \emph{Superstring Perturbation Theory Revisited},
\href{https://arxiv.org/abs/1209.5461}{arXiv:1209.5461}.

\bibitem[Wit13]{Witten13}
Edward Witten,
\emph{Notes On Holomorphic String And Superstring Theory Measures
Of Low Genus},
arXiv:1306.3621v2 (2013), Section~5.4 and Appendix~C.
\href{https://arxiv.org/abs/1306.3621}{arXiv:1306.3621}.

\bibitem[Wit15]{Witten15}
Edward Witten,
\emph{The Super Period Matrix With Ramond Punctures},
\emph{Journal of Geometry and Physics} \textbf{92} (2015), 210--239;
arXiv:1501.02499, Sections~4--5.
\href{https://arxiv.org/abs/1501.02499}{arXiv:1501.02499}.

\end{thebibliography}
\end{document}